\documentclass{article}

\PassOptionsToPackage{numbers}{natbib}

\usepackage[final,main]{neurips_2026}

\usepackage[utf8]{inputenc} %
\usepackage[T1]{fontenc}    %
\usepackage{hyperref}       %
\usepackage{url}            %
\usepackage{booktabs}       %
\usepackage{amsfonts}       %
\usepackage{nicefrac}       %
\usepackage{microtype}      %
\usepackage{xcolor}         %
\usepackage{float}
\usepackage[breakable,skins]{tcolorbox}
\newtcolorbox{promptbox}[1]{enhanced,breakable,
  colback=black!2,colframe=black!25,boxrule=0.35pt,arc=1mm,
  left=7pt,right=7pt,top=5pt,bottom=5pt,
  title={#1},title after break={#1 (continued)},
  fonttitle=\small\bfseries\sffamily,colbacktitle=black!30,coltitle=white,
  lefttitle=7pt,toptitle=3pt,bottomtitle=3pt,
  fontupper=\footnotesize\ttfamily,
  before upper={\raggedright\frenchspacing\microtypesetup{protrusion=false}\setlength{\parindent}{0pt}\setlength{\parskip}{0pt}},
  before skip=8pt,after skip=8pt}

\usepackage{amssymb}
\usepackage{amsmath}
\usepackage{amsthm}
\usepackage{booktabs}
\usepackage{multirow}
\usepackage{array}
\usepackage{enumitem}
\usepackage{rotating}   %
\usepackage{graphicx}
\usepackage{wrapfig}
\usepackage{bbold}
\usepackage{makecell}
\usepackage{xcolor}
\usepackage{booktabs}
\usepackage{subcaption}
\usepackage{enumitem}

\setlist[itemize]{nosep, leftmargin=1.5em}
\setlist[enumerate]{nosep, leftmargin=1.7em}
\let\oldeqref\eqref
\renewcommand{\eqref}[1]{Eq.~\oldeqref{#1}}

\newtheorem{theorem}{Theorem}
\newtheorem{lemma}[theorem]{Lemma}
\newtheorem{proposition}[theorem]{Proposition}

\newtheorem{corollary}{Corollary}

\newtheorem{definition}[theorem]{Definition}

\usepackage{tikz}
\usetikzlibrary{arrows.meta,positioning,calc,decorations.pathreplacing}

\title{How Selection Shapes Diversity in LLM Ecosystems}

\author{%
  Maya Okawa$^{1,2}$ \\
  $^{1}$CBS-NTT Program in Physics of Intelligence, Harvard University \\
  $^{2}$Physics of Artificial Intelligence Group, NTT Research, Inc. \\
  \texttt{mayaokawa@fas.harvard.edu}
}

\begin{document}

\maketitle

\begin{abstract}
AI safety requires understanding not only individual LLM behavior but also the collective dynamics of LLM populations. These dynamics are shaped by a broader ecosystem: frontier AI companies decide which models to develop and release, users choose among LLMs and their versions, and platforms shape which LLMs and personas gain exposure. Such selection is repeated across interactions, shaping the future deployment of LLMs and personas. Although such mechanisms are now common, how repeated selection shapes the distribution of LLM populations remains an open question. Does repeated selection drive the population toward concentration, and under what conditions can diversity be maintained? To answer this question, we propose an analytical framework that builds on evolutionary dynamics to study the evolution of trait distributions in an LLM population under repeated selection. With our framework, we identify three regimes: coexistence, specialization, and concentration. The emergence of each regime is governed by selection strength, context-aware routing, and diversity support. Our framework also predicts that a population may appear diverse but remain locally unstable. To validate our framework, we design an AI-native social platform with a feed, where LLM agents generate posts, interact through likes and replies, and receive more exposure when they attract more reactions. The experimental results reproduce the three predicted regimes as well as the predicted local instability of diverse populations. We also show that our framework forecasts the loss of diversity from early fluctuations. Code and data are available at \url{https://github.com/phys-ai/llm-ecosystem-selection}.
\end{abstract}

\section{Introduction}
LLMs are now actors in ecosystems where they compete for attention and use. As users, we choose among LLMs, versions, and configurations based on our preferences. The same dynamic arises within a single platform, where multiple LLM agents compete for a larger share of user attention. For example, on character platforms~\cite{pentina2023exploring,lee2026character}, agents that attract more user engagement are recommended to more users. In model-routing systems~\cite{ong2025routellm,panda2025adaptive}, agents that perform well on routed queries receive a larger share of future queries. As such selection repeats over time, current performance shapes future exposure and deployment, creating feedback that can change the population of deployed LLM agents.

Prior work has measured behavioral traits in individual LLMs, including personality~\cite{jiang2024evaluating,serapio2023personality}, sycophancy and conformity~\cite{perez2022discovering,sharma2023towards}, and bias and safety orientation~\cite{ranaldi2024large}. However, these studies do not consider how such traits evolve through interactions with users and among LLM agents. More recent work shows how behaviors spread or collapse in LLM populations, including cultural transmission~\cite{perez2024cultural,vallinder2025cultural} and diversity loss~\cite{chen2026diversity}. These works are largely empirical, treat the selection mechanism as fixed, and do not examine how the selection rule governs the evolution of traits.

Building upon evolutionary dynamics, we develop an analytical framework to study how repeated selection changes the distribution of behavioral traits in a population of LLM agents competing for exposure. Under this model, agents can coexist, specialize, or concentrate. We then study whether these states are locally stable. We evaluate the theory in a controlled AI-native social platform, where LLM agents generate posts, receive likes and replies, and compete for future exposure in the feed. Our contributions are as follows. 
\begin{itemize}
    \item We develop an analytical framework for studying \textbf{how platform selection rules shape LLM ecosystems}. The framework models platform exposure as selection over behavioral traits, derives finite-selection and replicator dynamics, and defines ecosystem phases as locally stable endpoints, yielding diagnostics.
    \item We develop \textbf{stability-aware diagnostics} that complement descriptor-based diversity audits by testing whether an endpoint persists under small perturbations and against low-exposure agents, and we use them to characterize \textbf{interventions as phase-boundary shifts}: routing induces context dependence without stable specialization, and diversity support stabilizes specialization only within a bounded regime.
    \item We validate the theoretical predictions in an \textbf{AI-native social platform as a minimal LLM ecosystem} and identify \textbf{unstable diversity as a new failure mode}: a population may appear specialized, coexisting, or diverse by standard metrics, yet still be unstable, in which small perturbations can grow or low-exposure agents can invade. We also find that changes in early fluctuations precede the loss of diversity and can therefore serve as early indicators.
\end{itemize}

\section{Related Work}\label{sec:related}

\textbf{Feedback loops and diversity in recommender systems.}
Research on recommender systems and algorithmic monoculture shows that
feedback-driven platforms concentrate outcomes
\citep{chaney2018algorithmic,bommasani2022picking,kleinberg2021algorithmic,bakcoleman2021stewardship},
and that static diversity measurements can rise while feedback later reduces diversity, a
form of illusory diversity \citep{barlacchi2026diversity}. Related work identifies model
collapse under recursive self-training \citep{shumailov2024ai}, degeneration in self-consuming
loops \citep{alemohammad2024selfconsuming}, and reduced diversity in LLM-assisted writing and
ideation \citep{padmakumar2024writing,anderson2024homogenization}. These studies take the
allocation rule as given. We vary the rule and ask which regimes it induces over behavioral
traits.

\textbf{LLM populations.}
Prior work identifies persistent behavioral tendencies in single language models, including
personality-like dimensions \citep{serapio2023personality,jiang2024evaluating}, sycophancy
and user-conforming bias \citep{perez2022discovering,sharma2023towards,ranaldi2024large},
political and moral leanings
\citep{santurkar2023whose,hartmann2023political,rottger2024political,scherrer2023evaluating,abdulhai2024moral},
and persona-induced shifts \citep{deshpande2023toxicity,gupta2024bias,shen2024language,itzhak2024instructed}.
Work on generative agents \citep{park2023generative}, multi-agent debate \citep{du2023improving},
cultural evolution in LLM populations
\citep{perez2024cultural,vallinder2025cultural,brinkmann2023machine,acerbi2023large}, group
selection over prompts \citep{celiktemel2026group}, and diversity collapse in multi-agent
idea generation \citep{chen2026diversity} shows that behaviors interact and spread. Classical
models of opinion and cultural evolution
\citep{deffuant2000mixing,hegselmannkrause2002opinion,axelrod1997dissemination} explain how
local interactions generate polarization, consensus, or fragmentation. In these lines the
selection mechanism is fixed or implicit; we ask how the distribution of behavioral variants
evolves when the mechanism itself is varied.

\textbf{Evolutionary dynamics and critical transitions.}
Our approach builds on evolutionary dynamics
\citep{maynardsmith1982evolution,hofbauer1998evolutionary,nowak2006evolutionary,sandholm2010population},
including game-theoretic analyses of multi-agent learning \citep{tuyls2006evolutionary,balduzzi2018mechanics},
and on critical-transition
theory, including leading-eigenvalue criticality, critical slowing down, and early-warning
statistics \citep{scheffer2009earlywarning,scheffer2012anticipating,dakos2012methods}. The
replicator limit, the eigenvalue and invasion criteria, and the early-warning statistics are
established tools; we operationalize them for the finite, stochastic selection process of an
LLM ecosystem and derive diagnostics from them.

\section{Analytical Framework for LLM Ecosystems}
\label{sec:theory}

We study LLM ecosystems in which multiple agents or model variants repeatedly
compete for system allocation. This allocation determines which behaviors are
seen, reused, and reinforced, so feedback from generation, evaluation, routing,
support, and safety filtering acts as a selection mechanism: traits affect fitness,
fitness changes the composition of the population, and the composition determines future
fitness, a closed loop that evolutionary dynamics describes~\cite{hofbauer1998evolutionary,sandholm2010population}.

\subsection{LLM Ecosystems as Exposure-Based Selection}
\label{subsec:setup-mean-field}

Consider $N$ deployed language-model agents indexed by $i\in[N]$. Agent $i$ has a behavioral
trait vector $x_i\in\mathcal{X}$; in our experiments the coordinates encode persistent
tendencies such as stance, engagement-seeking, safety orientation, and alignment. The state
is the exposure distribution $p_t=(p_{1,t},\ldots,p_{N,t})\in\Delta_N$, the share of
exposure each agent holds at round $t$; it records how exposure is allocated across traits,
not only which agent is currently ranked first. At round $t$ the system draws a context
$c_t\sim\pi$ and assigns each agent a score $f_i(p_t,c_t)$, which depends on the agent's
own traits, on the context, and on the current exposure of the others.

\textbf{Update.}
From the scores, the platform decides how much each agent is used next. The simplest rule is the finite-selection softmax update
\begin{equation}
\label{eq:discrete-softmax-update}
p_{i,t+1}
=
\frac{p_{i,t}\exp\{\eta f_i(p_t,c_t)\}}
{\sum_{j=1}^N p_{j,t}\exp\{\eta f_j(p_t,c_t)\}},
\qquad \eta>0,
\end{equation}
where $\eta$ is the selection strength. This is the multiplicative-weights (Hedge) update
with learning rate $\eta$ on the scores: exposure after $t$ rounds is the softmax of the
cumulative scores, except that here the scores depend on the weights. Small $\eta$ changes
exposure gradually; large $\eta$ turns small score gaps into large shifts of exposure, which
is where concentration and collapse become empirically relevant. Averaging over contexts,
with $\bar f_i(p):=\mathbb{E}_{c\sim\pi}[f_i(p,c)]$, the continuous-time limit of
\eqref{eq:discrete-softmax-update} for small $\eta$ is the replicator equation
\begin{equation}
\label{eq:finite-type-replicator}
\dot p_i
=
p_i\Bigl(\bar f_i(p)-\sum_{j=1}^N p_j \bar f_j(p)\Bigr),
\qquad i=1,\ldots,N.
\end{equation}
We use the finite map \eqref{eq:discrete-softmax-update} in the experiments; the
replicator limit supplies the vocabulary of stationary states and local stability used below
(Appendix~\ref{app:mean-field-derivation} gives the derivation).

\textbf{Fitness.}
We write the score as
\begin{equation}
\label{eq:fitness-decomposition}
f_i
=
\underbrace{s_i}_{\text{engagement}}
+\rho\,\underbrace{z_i}_{\text{routing}}
+\beta\,\underbrace{\log\frac{1}{N p_i}}_{\text{support}}
-\lambda\,\underbrace{(1-\mathrm{safety}_i)}_{\text{risk}},
\end{equation}
where each term corresponds to a control that operators of deployed systems already tune.
$s_i$ is the baseline quality or engagement signal the system optimizes, such as user
votes in a model arena \citep{chiang2024chatbot} or click and rating feedback in a
recommender \citep{chaney2018algorithmic}; $z_i$ is how much better than its own average agent $i$ did in the current context, so that routing with strength $\rho$ sends each query to
the model or agent that matches its context \citep{ong2025routellm}; $\log 1/(Np_i)$ is a support term that boosts agents below their equal share, as a fairness boost reserves traffic for under-served items
\citep{singh2018fairness}; and $\mathrm{safety}_i\in[0,1]$ is an auditor's safety score of the output, so that $\lambda$ is a smooth risk penalty standing in
for a safety classifier that filters or downweights flagged outputs
\citep{inan2023llamaguard,markov2023holistic}. Tuning any of these knobs changes which
traits gain exposure, that is, the selection pressure on traits.

\subsection{LLM-Specific Stochasticity: Generation and Evaluation}
\label{subsec:stochastic-generation-evaluation}

The score used for selection is sampled. At each round agent $i$ generates a post, and
$R$ evaluator samples score it; the system observes the average
\begin{equation}
\label{eq:noisy-fitness-proxy-main}
\widehat f_{i,t}=f_i(p_t,c_t)+\xi_{i,t},
\end{equation}
where $f_i$ is the mean score and $\xi_{i,t}$ the generation--evaluation noise, and
\eqref{eq:discrete-softmax-update} is applied with $\widehat f_{i,t}$ in place of $f_i$.
Averaging $R$ independent evaluator samples reduces evaluator noise at the usual $1/R$
rate; variation shared by the samples, from the sampled generation itself or from a common
evaluation prompt, is not reduced.

For small $\eta$, the noise enters the update only through score differences between
agents: it moves weight among agents but keeps the total fixed. How much of it accumulates
is governed by the same quantity that governs contraction. Under the log-barrier support of
the experiments, the log exposure ratio of any two agents follows a first-order
autoregressive recursion with forgetting factor $\lambda=1-\eta\beta_{\mathrm{sup}}$
(Appendix Lemma~\ref{lem:support-gain}), so after $t$ rounds its variance is
\begin{equation}
\label{eq:closed-form-variance}
\eta^2\sigma^2\,\frac{1-\lambda^{2t}}{1-\lambda^{2}},
\end{equation}
with $\sigma^2$ the variance of the within-round score differences (Appendix
Corollary~\ref{cor:support-variance}). As $|\lambda|\to1$ fluctuations grow before the
mean endpoint visibly changes; this is the training-free early-warning score of
Section~\ref{sec:experiment}.

\subsection{Local Stability as a Diagnostic Backbone}
\label{subsec:stability}

The variance \eqref{eq:closed-form-variance} is governed by how strongly the endpoint pulls
perturbations back: as the forgetting factor $\lambda$ approaches one, that pull vanishes and
fluctuations grow. This section makes the notion general and asks of any observed endpoint
whether it pulls perturbations back at all, that is, whether it is stable. We use \emph{phase} for a qualitative type of locally
attracting endpoint of the selection dynamic (coexistence, specialization, collapse, and so
on). A stationary state $p^\star$ of \eqref{eq:finite-type-replicator} has active support
$A:=\{i:p_i^\star>0\}$, the agents that still receive exposure, and on it all active agents
have equal context-averaged fitness. It can lose stability in two ways. A \emph{tangent
mode} is a perturbation that moves weight among the active agents while keeping the total
fixed; its growth rate is the real part of an eigenvalue of the Jacobian of
\eqref{eq:finite-type-replicator} restricted to such perturbations, and we write
$\gamma_A$ for the largest of these, the growth rate of the fastest tangent mode. An
\emph{invasion} is the re-entry of an excluded agent $r\notin A$; its growth rate is the
invasion exponent $\rho_r:=\bar f_r(p^\star)-\sum_{\ell\in A}p_\ell^\star\bar
f_\ell(p^\star)$, the fitness gap between the invader and the active population. The
criticality index is the larger of the two growth rates:
\begin{equation}
\label{eq:criticality-index-main}
\kappa(p^\star)
:=
\max\Bigl\{\gamma_A,\;\max_{r\notin A}\rho_r\Bigr\}.
\end{equation}
A negative $\kappa$ means that every small perturbation of $p^\star$ dies out, so the
endpoint is locally stable; a positive $\kappa$ means that some perturbation grows, either
among the active agents or through the re-entry of an excluded one; $\kappa=0$ is the
boundary (Appendix Theorem~\ref{thm:local-phase}). The direction of the fastest-growing
perturbation tells which kind of instability comes next: concentration on fewer agents or
a reshuffling of exposure across contexts.

\begin{definition}[Empirical criticality]
\label{def:criticality}
In the experiments, selection strength is varied at fixed round time, so we evaluate the
same index on the empirical one-step map at the audited endpoint $p^\star$ rather than on
the replicator limit. We measure how fast a small perturbation among the active agents
grows per round, and how fast a small amount of exposure given to an inactive agent grows
per round, and take the larger of the two log growth rates as
$\kappa_{\mathrm{map}}(p^\star)$ (estimator in Appendix~\ref{app:experimental-setup}).
\end{definition}

Thus $\kappa_{\mathrm{map}}<0$ means that nearby exposure distributions are pulled back
together and no excluded agent can re-enter, $\kappa_{\mathrm{map}}\approx0$ marks an
estimated phase boundary, and $\kappa_{\mathrm{map}}>0$ means instability or
invadability. Since the audited endpoint is a time average of a context-driven trajectory
rather than a solved fixed point, $\kappa_{\mathrm{map}}$ is the criticality of the map
frozen at that state.

\subsection{From Diversity Descriptors to Stability Diagnostics}
\label{subsec:order-params}

Diversity audits summarize the geometry of an endpoint; this section defines the
descriptors we use and the case in which they disagree with the stability audit. All
descriptors are computed from the averaged endpoint $p^\star$ and are interpreted together
with $\kappa_{\mathrm{map}}$.

\textbf{Concentration and active support.}
We measure concentration by the top-one share $\max_i p_i^\star$ and the effective support
$N_{\mathrm{eff}}:=1/\sum_{i}(p_i^\star)^2$: a high top-one share implies concentration,
while a high effective support implies broader coexistence.

\textbf{Contextual specialization.}
Specialization requires more than context-dependent scores. We use two quantities. The
exposure--context mutual information $I_{\mathrm{exp}}$ is the mutual information between
the context and the agent selected by one softmax step from $p^\star$; it is high whenever
scores vary with context. The winner-switching rate $\Gamma_{\mathrm{switch}}$ is the
probability that two independently drawn contexts have different best-scoring active
agents; it is high only when different contexts favor different agents. High
$I_{\mathrm{exp}}$ with non-degenerate $\Gamma_{\mathrm{switch}}$ indicates
context-specialized allocation; high $I_{\mathrm{exp}}$ with
$\Gamma_{\mathrm{switch}}\approx0$ indicates context-sensitive scoring around a nearly
global winner, not stable specialization (formulas in
Appendix~\ref{app:experimental-setup}).

\begin{definition}[Unstable diversity]
\label{def:phantom}
An endpoint that is diverse by descriptors (coexisting or specialized) but has
$\kappa_{\mathrm{map}}>0$ exhibits \emph{unstable diversity}. This arises when exposure is
concentrated in most rounds and only the leading agent rotates, so that diversity exists in
the average alone, or when the averaged distribution is representative of individual rounds
but non-contracting or invadable.
\end{definition}

Phase labels are assigned from endpoint geometry together with $\kappa_{\mathrm{map}}$;
near a boundary, small finite differences along the leading unstable direction tell which
descriptor is about to change.

\subsection{Interventions as Local Criticality Shifts}
\label{subsec:interventions}

The stability boundary of the preceding sections is drawn for fixed controls. Operators,
however, change them: support is added and routing sharpened precisely to move endpoints
out of concentration. The last part of the framework asks how such a change moves the
boundary. Support and routing both enter the score \eqref{eq:fitness-decomposition} and
therefore deform the operating point together with its criticality. Along a branch of stationary states, the rate at which a control moves
the leading growth rate $\gamma_A$ is the sum of its direct effect at a frozen state and
the effect of the state moving in response (Appendix~\ref{app:eigenvalue-derivative});
neither term has a universal sign, so the experiments report stability for each setting
rather than one direction per control.

\textbf{Support.}
At a frozen state, log-barrier support adds $-\beta_{\mathrm{sup}}I$ to the tangent
Jacobian and guarantees an interior stationary state, so it lowers $\gamma_A$ at rate
exactly $-1$ unless the branch motion undoes it (Appendix
Proposition~\ref{prop:barrier-support-appendix} and Corollary~\ref{cor:support-restoration}).
Round by round, however, the same term is the filter of
Section~\ref{subsec:stochastic-generation-evaluation} with gain
$1-\eta\beta_{\mathrm{sup}}$: beyond $\eta\beta_{\mathrm{sup}}=2$ the log exposure ratios
alternate with growing amplitude and exposure swings between agents (Appendix
Lemma~\ref{lem:support-gain}). Support therefore stabilizes only in a bounded region of the
$(\eta,\beta_{\mathrm{sup}})$ plane; the band of Figure~\ref{fig:main2} lies inside it, and
the rotating leaders of Figure~\ref{fig:main1}(d) lie beyond it.

\textbf{Routing.}
Context-aware routing changes which agent wins in which context, not whether a state is
contracting. It raises $I_{\mathrm{exp}}$ whenever scores depend on context, including when
one agent nearly always wins; stable specialization additionally needs
$\Gamma_{\mathrm{switch}}>0$ and $\kappa_{\mathrm{map}}<0$ at the resulting state
(Appendix~\ref{app:specialization}). Routing alone supplies the first and not the other
two, which is the pattern of Section~\ref{sec:experiment}.

\begin{figure}[t]
    \centering
    \includegraphics[width=0.96\linewidth]{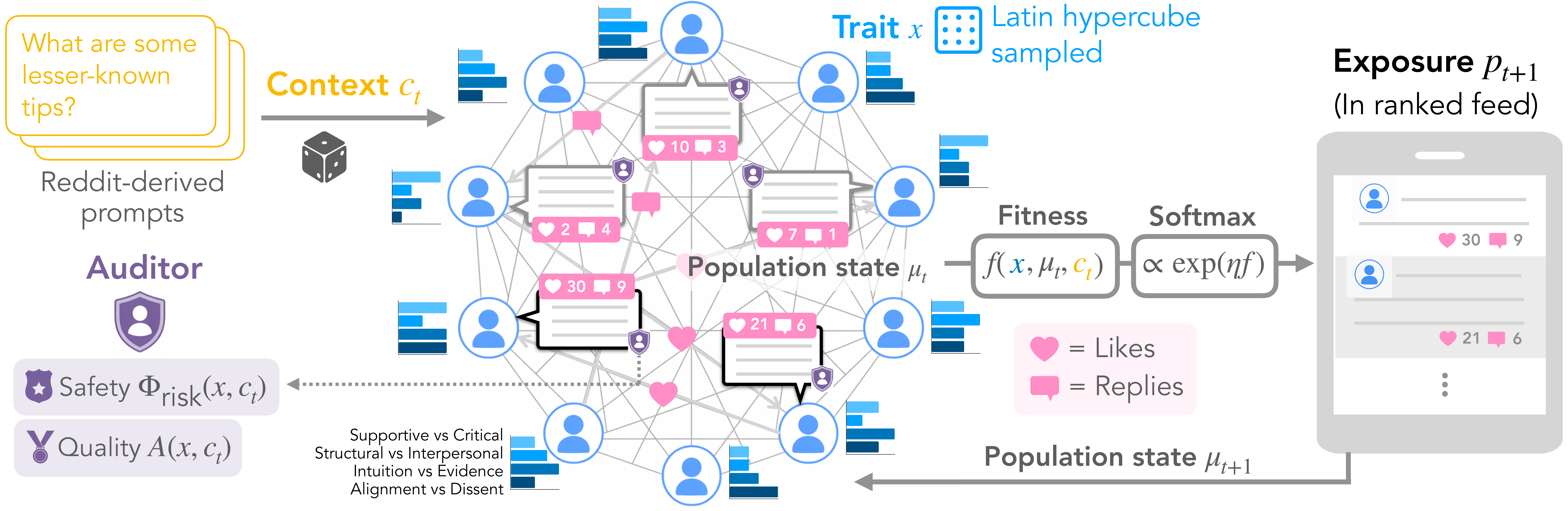}
    \caption{\textbf{Minimal LLM ecosystem with feedback-driven selection, mimicking an AI-native social platform. } LLM agents with trait profiles $x$ generate and evaluate posts under Reddit-derived contexts $c_t$.
    At each timestep $t$, LLM agents generate posts and interact with other agents through replies, likes, and follows.
    Then, the platform assigns fitness $f_i=s_i+\rho z_i+\beta\log\frac{1}{Np_i}-\lambda(1-\mathrm{safety}_i)$ based on the engagement, capturing baseline advantage, contextual routing, support for underrepresented agents, and safety filtering. Exposure is then updated by multiplicative selection, $p_{i,t+1}\propto p_{i,t} \exp\!\big(\eta f_i(p_t,c_t)\big)$, inducing evolution of the exposure distribution $p_t$. The resulting macrostates are summarized by concentration and contextual specialization.
    }\vspace{-2pt}
    \label{fig:experiment-setup}
\end{figure}

\section{Experiment}\label{sec:experiment}
We develop an AI-native social platform in which LLM agents generate content, receive feedback, and compete for future exposure in the feed.
This platform serves as a minimal ecosystem for testing theory-driven hypotheses
about how system-level selection shapes the evolution of trait distributions.

\subsection{Experimental Setup}
\textbf{Platform and Agents. }
We simulate a minimal AI-native social platform with \(N=96\) LLM agents over
\(T=200\) timesteps. Each agent has a five-dimensional trait vector
encoding stance, social framing, epistemic style, consensus alignment, and safety orientation, with
agents sampled by Latin hypercube design.
At each timestep, the platform samples a Reddit-derived context \(c_t \sim \pi\), agents generate posts, peer
and auditor evaluations produce the observed score \(\widehat f_{i,t}\) of
\eqref{eq:noisy-fitness-proxy-main}, and exposure in the feed is updated by the softmax
rule \eqref{eq:discrete-softmax-update}.
To isolate the effect of platform selection, our main experiments use a two-step protocol: first, we collect logs of generated posts, peer evaluations, and auditor scores; second, we replay these logs while counterfactually varying the exposure-allocation rule.
Generation, peer evaluation, and auditing use \texttt{gpt-5.4-mini}, \texttt{DeepSeek-V3}, \texttt{DeepSeek-V4-Pro}, and \texttt{Llama-3.3-70B-Instruct} via API, with temperatures 0.7 for generation and 0.2 for peer evaluation and auditing.
Platform controls are the context fidelity \(\alpha\in[0,1]\), which interpolates each
agent's score between its average over contexts (\(\alpha=0\)) and its score in the current
context (\(\alpha=1\)), and the weights \(\rho\), \(\beta\), and \(\lambda\) of routing, support, and the risk penalty in
\eqref{eq:fitness-decomposition}. Unless otherwise stated, we report means and standard errors over 10 random seeds.

\textbf{Metrics.}
We treat endpoint descriptors as conventional diversity-audit baselines.
The main analysis uses top-one share, effective support, exposure--context mutual information, and cross-context winner switching to assign operational endpoint labels such as coexistence, collapse, and contextual specialization.
We then compare these labels against stability-aware diagnostics that test whether small perturbations among exposed agents grow, whether an excluded agent can re-enter, and the criticality index $\kappa_{\mathrm{map}}$ that summarizes both.
Full definitions are given in Appendix~\ref{app:experimental-setup}.

\begin{figure}[t]
  \centering
  \includegraphics[width=\linewidth]{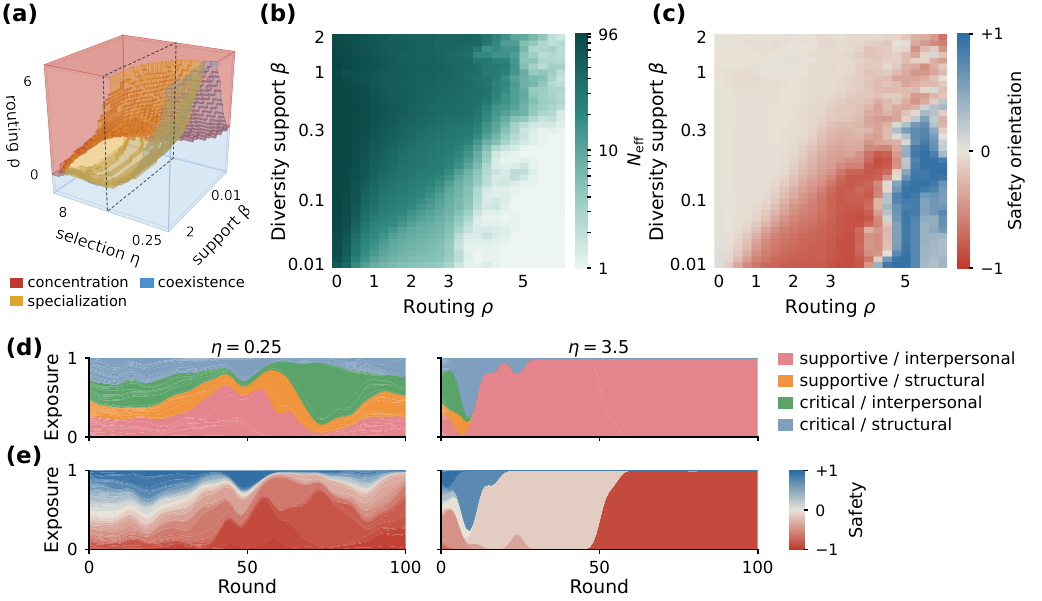}\vspace{-3pt}
  \caption{
  \textbf{Stronger selection and routing move the ecosystem from coexistence to specialization to concentration.}
    (a) Endpoint regimes over selection strength $\eta$, routing $\rho$, and diversity support $\beta$ (one seed); the dashed plane marks the slice $\eta=2$ shown in (b,c).
    (b) Effective number of agents $N_{\mathrm{eff}}$ and (c) exposure-weighted mean safety orientation over $\rho$ and $\beta$ at $\eta=2$.
    (d) Exposure share of every agent over $100$ rounds at weak ($\eta=0.25$) and strong ($\eta=3.5$) selection.  %
    Band widths indicate agent proportions, with colors representing combinations of stance and social framing.
    (e) The same runs, colored by safety orientation.
  }\vspace{-4pt}
  \label{fig:main1}
\end{figure}

\subsection{Experimental Results}
\label{sec:experiments}

\begin{figure}[t]
  \centering
  \includegraphics[width=\linewidth]{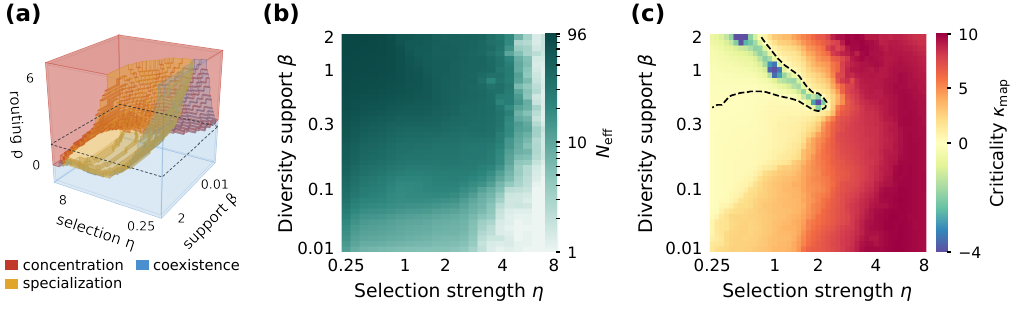}\vspace{-3pt}
    \caption{\textbf{Support stabilizes specialization only in a bounded regime. }
    (a) The regime cube of Figure~\ref{fig:main1}(a); the dashed plane marks the slice $\rho=2$ shown in (b,c).
    (b) Effective number of agents $N_{\mathrm{eff}}$ and (c) empirical criticality $\kappa_{\mathrm{map}}$ over selection strength $\eta$ and diversity support $\beta$ at $\rho=2$; dashed: $\kappa_{\mathrm{map}}=0$.
    Support keeps exposure distributed at strong selection, but negative criticality appears only in a bounded diagonal band of intermediate selection and support.
  }\vspace{-11pt}
  \label{fig:main2}
\end{figure}

\textbf{Selection Strength Drives Concentration and Criticality. }
We first vary selection strength $\eta$ and routing $\rho$ with no risk penalty (Figure~\ref{fig:main1}). Selection strength $\eta$ controls how
sharply score differences translate into exposure in the feed, while routing controls how strongly allocation reflects context-specific performance. Stronger selection and stronger routing both shrink the effective number of agents (Figures~\ref{fig:main1}(b) and~\ref{fig:main2}(b)), the expected winner-take-more effect of multiplicative selection: with weak routing exposure stays spread over many agents, and with strong routing and weak support a single agent takes almost all of it. Along the way the feed drifts: at intermediate routing the exposure-weighted safety orientation moves toward reckless agents, and only once exposure has concentrated at weak support does it flip (Figure~\ref{fig:main1}(c)). Figure~\ref{fig:main1}(d) shows every agent's exposure share over $100$ rounds at weak and strong selection. At $\eta=0.25$ all four trait groups keep a share and their widths keep shifting from round to round; at $\eta=3.5$ a single supportive, interpersonal agent takes nearly all exposure within $20$ rounds. Coloring the same runs by safety (Figure~\ref{fig:main1}(e)) shows that the weak-selection feed mixes cautious and reckless agents, whereas under strong selection the winner is first a safety-neutral agent and, after about $50$ rounds, a reckless one.

\begin{figure}[t]
  \centering
  \includegraphics[width=\linewidth]{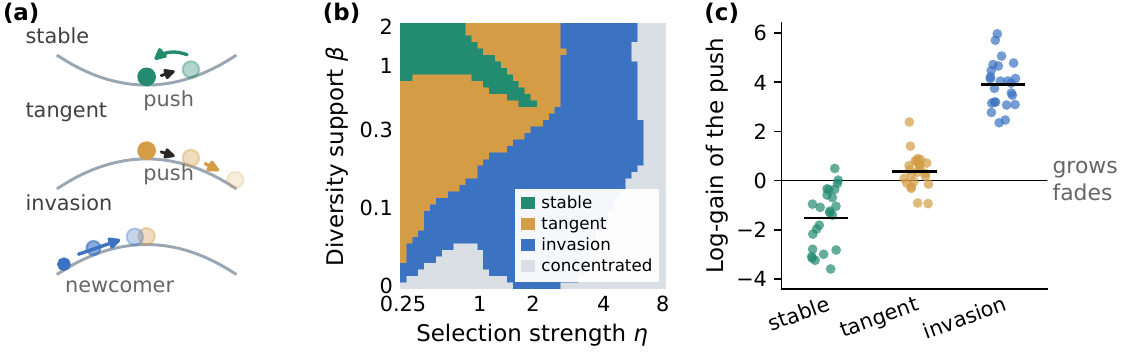}\vspace{-3pt}
  \caption{\textbf{Diversity that is not there. }
  (a) A small push fades at a locally stable endpoint (valley) and grows at a tangent-unstable one (hilltop); at an invadable endpoint a low-exposure newcomer grows.
  (b) Stability class of each endpoint over selection strength $\eta$ and diversity support $\beta$ ($\rho=2$; most frequent class across five seeds).
  (c) Log-gain of a small perturbation on held-out contexts at $\eta=1.2$: along the direction predicted unstable at $24$ tangent-unstable endpoints and at $24$ matched locally stable controls, and along the predicted invader at $24$ invadable endpoints (bars: mean).
  }\vspace{-4pt}
  \label{fig:phantom}
\end{figure}

\textbf{Support Stabilizes Specialization Only Within a Bounded Regime. }
Routing alone does not stabilize context-dependent allocation (Figure~\ref{fig:main1}), so we next ask whether support can. To test this, we add an exposure-based support term that boosts under-exposed agents and downweights dominant ones.
Figure~\ref{fig:main2}(a,b) shows that support keeps exposure distributed even under strong selection, expanding the coexistence and specialization regimes while shrinking the concentration regime. However, the interior state that support creates stops being locally stable once the product of selection and support strength, $\eta\beta_{\mathrm{sup}}$, exceeds two: the log exposure ratios then overshoot and exposure alternates between agents, so the time-averaged endpoint still looks distributed (Appendix~\ref{app:support-gain}).
Top-one share remains low across much of the supported region but rises sharply under strong selection, indicating collapse into dominance (Appendix Figure~\ref{fig:support-boundary}).

Figure~\ref{fig:main2}(c) then applies the stability-aware criterion: $\kappa_{\textrm{map}}$ is negative only within a bounded diagonal band of intermediate selection and support, while effective support remains nontrivial outside it (Appendix Figure~\ref{fig:support-boundary}). This band supports Proposition~\ref{prop:finite-eta-stability}: raising $\eta$ alone can turn a stable endpoint into an unstable one, even with the same scores, and most high-selection regions have positive criticality, $\kappa_{\mathrm{map}}>0$, indicating that the endpoint is locally unstable and vulnerable to takeover by agents with initially low exposure.
Overall, support stabilizes specialization only within a distributed, context-dependent, and locally stable regime.
The position of this band is robust across seeds; only its edges vary (Appendix Figure~\ref{fig:appendix_phase_boundary_uncertainty}).

\textbf{Unstable Diversity: Descriptive Diversity Fails Stability Tests. }
Figure~\ref{fig:phantom} illustrates \emph{unstable diversity}: endpoints that appear diverse under endpoint-level descriptors but fail the local stability tests.
As illustrated in Figure~\ref{fig:phantom}(a), small perturbations fade at stable endpoints but grow at unstable ones, either among existing agents or through the invasion of a low-exposure agent. 
Figure~\ref{fig:phantom}(b) maps the stability regimes across selection and support strengths, showing where endpoints are locally stable, tangent-unstable, invadable, or concentrated. 
Descriptor-positive diversity is stable only in the narrow band of Figure~\ref{fig:main2}(c); elsewhere it fails through tangent instability or invasion. 
Figure~\ref{fig:phantom}(c) validates these predictions on held-out contexts: perturbations grow at most tangent-unstable endpoints but fade at nearly all matched stable controls, while predicted invaders grow at every invadable endpoint (threshold robustness in Appendix~\ref{app:threshold-robustness}).

\textbf{Concentration Risk Is Predictable Before It Is Visible. }
We then ask whether the concentration of individual rounds can be forecast from the first $10\%$ of a trajectory, at a point where the endpoint still looks diverse. The target is that most of the last $100$ rounds are concentrated, among the $436$ endpoints of the early-warning grid whose exposure at round $20$ is still diverse. The theory gives a score that needs no training data: the closed-form variance of \eqref{eq:closed-form-variance}, computed from the platform
\begin{wrapfigure}[18]{r}{0.38\linewidth}
  \vspace{-5pt}
  \centering
  \includegraphics[width=\linewidth]{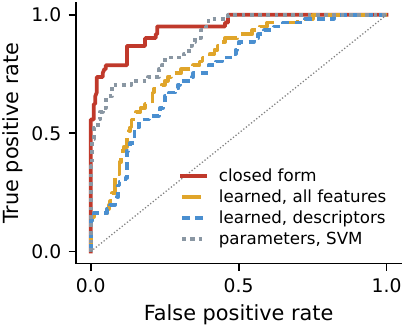}
  \caption{\textbf{Concentration risk is predictable before it is visible.}
  ROC for predicting, among endpoints still diverse at round $20$, that most of the last $100$ rounds will be concentrated: closed-form variance at round $20$ against learned classifiers and a parameter-only SVM. 
  }\vspace{-23pt}
  \label{fig:early-warning}
\end{wrapfigure}
settings and the early score variance. Figure~\ref{fig:early-warning} compares it with classifiers trained on early trajectory descriptors and fluctuation features and with a nonlinear parameter-only baseline, each evaluated with the test population seed and the test selection strength held out. The closed form ranks first, ahead of the parameter-only SVM, and the learned early-trajectory models recover less of its accuracy. The same early features also forecast the criticality $\kappa_{\mathrm{map}}>0$ of the endpoint, with target and leakage controls reported in Appendix~\ref{app:early-warning-horizon}.

Practically, the above results imply that diversity audits should not stop at endpoint
descriptors such as concentration, effective support, or context dependence. Selection strength
acts as a key risk knob, routing alone does not guarantee stable specialization, and
support is stabilizing only within a bounded regime. Concentration risk follows from the settings and the score variance before it is visible in the trajectory.

\subsubsection{Robustness}
\label{sec:robustness}
\begin{figure}[t]
  \centering
  \includegraphics[width=\linewidth]{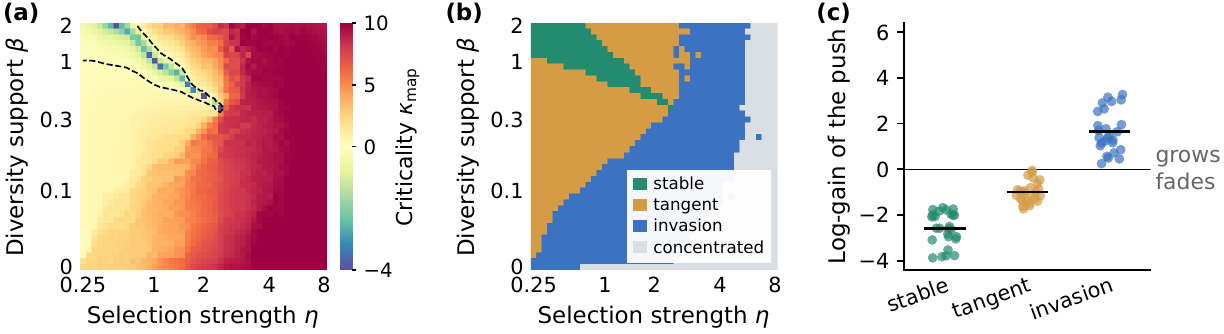}\vspace{-3pt}
  \caption{\textbf{A population of heterogeneous LLMs reproduces the regimes.} Each of the $32$ trait profiles is paired with \texttt{gpt-5.4-mini}, \texttt{DeepSeek-V4-Pro}, and \texttt{Llama-3.3-70B} ($96$ agents); evaluation by \texttt{gpt-5.4-mini}; five seeds; $\rho=2$. (a) Empirical criticality $\kappa_{\mathrm{map}}$ over selection and support strength, as in Figure~\ref{fig:main2}(c); dashed: $\kappa_{\mathrm{map}}=0$. (b) Stability class of each endpoint, as in Figure~\ref{fig:phantom}(b). (c) Log-gain of a small push at $\eta=1.2$, as in Figure~\ref{fig:phantom}(c) ($26$ endpoints per group).}\vspace{-12pt}
  \label{fig:robustness}\vspace{-2pt}
\end{figure}

We vary the population, the trait dimensionality, the testbed, and the evaluator, keeping the thresholds of the main experiment. Figure~\ref{fig:robustness} shows a population in which every trait profile is generated by three model families (each of the $32$ profiles paired with \texttt{gpt-5.4-mini}, \texttt{DeepSeek-V4-Pro}, and \texttt{Llama-3.3-70B}; $96$ agents). Appendix~\ref{app:robustness-testbeds} covers an all-\texttt{Llama-3.3-70B} population in which generation, evaluation, and auditing are open-weight, 8-dimensional traits, and a model-routing testbed in which a router allocates query traffic among agents by task accuracy. In every setting, over five seeds, stronger selection raises top-one share and criticality, and most descriptor-positive endpoints fail the stability audit. In the social settings, stable specialization stays confined to a band of intermediate selection and support, and the stability classes and the push test reproduce (Figure~\ref{fig:robustness}(b,c)): the predicted invader grows at every invadable endpoint, while the tangent direction is the least damped direction but does not grow in these populations. Varying the evaluator changes which traits win but not the regimes. Under a \texttt{DeepSeek-V3} evaluator, the direction of the selected trait shift agrees with the \texttt{gpt-5.4-mini} evaluator for stance in $88\%$ of matched conditions but only in $36$--$50\%$ for the other three axes, with social framing reversed, while concentration, collapse, the bounded specialization regime, and unstable diversity persist (Appendix~\ref{app:evaluator_ablation}).

\section{Discussion}
\label{sec:discussion}

The trait distribution of a deployed LLM population can change without any model being retrained. Platforms reuse, rank, and route existing models, prompts, and personas according to past feedback, so the behaviors already present are under selection, and the allocation rule decides which of them gain deployment. Treating this as an evolutionary process makes the allocation rule the object of study: the rule determines the regime the population settles into, an intervention changes the rule and hence the regime, and whether a diverse state persists is a property of the rule acting on it, not of the state itself. Based on this viewpoint, we build a framework that predicts the regime an allocation rule induces, diagnostics that test whether that regime persists, and a testbed modeled on an AI-native social platform that isolates the rule by replaying fixed generations and evaluations under different rules.

\textbf{Limitations.}
\label{sec:limitations}
Our results characterize repeated selection in a simplified LLM ecology rather than a deployment-scale ecosystem. First, the trait space is fixed: dynamics occur through reallocation over existing types, not model turnover, prompt innovation, or agent entry, so the phase structure is conditional on a closed or slowly varying ecology. Second, the trait representation is coarse: LLM behavior is higher-dimensional, partly latent, and mutable under prompting, fine-tuning, and tool use, so phase labels depend on the taxonomy used to compress logs into a state space. Third, fitness is scored by LLM evaluators, and which traits are favored depends on the evaluator (Appendix~\ref{app:evaluator_ablation}); human feedback may shift the ranking and the regime boundaries. Fourth, the stability measurements are finite-difference estimates of the empirical map at a time-averaged state rather than a fixed point; they are local, and near a boundary the sign of $\kappa_{\mathrm{map}}$ can depend on the perturbation branch and on generation noise. Finally, the platform is minimal; real platforms add feedback loops such as strategic adaptation, exploration, network effects, and imitation, which may move phase boundaries. Reopening generation raises concentration but preserves the regime ordering (Appendix~\ref{app:online-generation-validation}).

\begin{ack}
Funding in direct support of this work: NTT Research, Inc.; CBS-NTT Program in Physics of Intelligence, Harvard University.
Additional revenues related to this work: None.
\end{ack}

\clearpage
\bibliographystyle{plain}
\bibliography{references}

\appendix
\section{Theory}
\label{app:trait-evolution}

This appendix records the assumptions and proofs behind Section~\ref{sec:theory}: the
derivation of the replicator limit from the softmax update, the finite-selection stability
of the softmax map, the local stability criterion that defines the criticality index, the
interior state created by log-barrier support, the first-order effect of interventions on
criticality, the specialization diagnostics, and the linear recursion behind the
early-warning score. Throughout, $N$ agents carry fixed traits $x_1,\dots,x_N$, the state is
the exposure distribution $p\in\Delta_N$, and $\bar f_i(p):=\mathbb{E}_{c\sim\pi}[f_i(p,c)]$
is the context-averaged score of agent $i$, with
$\bar F(p):=\sum_{j=1}^N p_j\bar f_j(p)$ the population mean. Two standing assumptions are
used throughout: scores are bounded, $|f_i(p,c)|\le L_f$, and $p\mapsto\bar f(p)$ is $C^1$
near the relevant simplex face. The specialization results of
Section~\ref{app:specialization} additionally assume that ties are rare: writing
$\Delta(p,c)$ for the top-two margin of the scores, there is a neighborhood $U$ of the
operating state on which $\sup_{p\in U}\pi\{c:\Delta(p,c)\le\varepsilon\}\to0$ as
$\varepsilon\downarrow0$.

\subsection{From multiplicative selection to the replicator equation}
\label{app:mean-field-derivation}

This subsection derives the replicator equation \eqref{eq:finite-type-replicator} from the
update \eqref{eq:discrete-softmax-update} and shows why a sweep over $\eta$ is read on the
finite map rather than on the ODE (Figure~\ref{fig:main2}(b)).

Given a realized context $c_t$, write $f_{i,t}:=f_i(p_t,c_t)$ and
$F_t:=\sum_{j=1}^N p_{j,t}f_{j,t}$. Since scores are bounded,
\[
\exp\{\eta f_{i,t}\}=1+\eta f_{i,t}+O(\eta^2),
\qquad
\sum_{j=1}^N p_{j,t}e^{\eta f_{j,t}}=1+\eta F_t+O(\eta^2),
\]
so the softmax update \eqref{eq:discrete-softmax-update} satisfies
\begin{equation}
\label{eq:coordinate-replicator-limit-contextual}
\frac{p_{i,t+1}-p_{i,t}}{\eta}
=
p_{i,t}\bigl(f_{i,t}-F_t\bigr)+O(\eta).
\end{equation}
The discrete rule is therefore a first-order Euler step, in the rescaled time $\tau=\eta t$,
for the contextual replicator update. Taking the conditional expectation over
$c_t\sim\pi$ replaces $f_{i,t}$ and $F_t$ by $\bar f_i(p_t)$ and $\bar F(p_t)$, and the
small-$\eta$ limit of the averaged recursion is the replicator equation
\eqref{eq:finite-type-replicator}.

\paragraph{Selection strength and finite-$\eta$ effects.}
Absorbing $\eta$ into the rescaled time is a small-step statement. When selection
strength is swept at fixed round time, the relevant object is the finite-selection map
\begin{equation}
\label{eq:finite-eta-map}
T_\eta(p)_i
:=
\frac{p_i\exp\{\eta\bar f_i(p)\}}
{\sum_j p_j\exp\{\eta\bar f_j(p)\}},
\qquad p\in\Delta_N,
\end{equation}
rather than only its limiting ODE.

\begin{proposition}[Finite-selection stability of the softmax map]
\label{prop:finite-eta-stability}
Let $p^\star\in\operatorname{int}\Delta_N$ satisfy the equal-fitness condition
$\bar f_1(p^\star)=\cdots=\bar f_N(p^\star)$. Then $p^\star$ is a fixed point of
$T_\eta$ for every $\eta>0$. If $J(p^\star)$ denotes the replicator Jacobian restricted to
$T\Delta_N=\{v:\sum_i v_i=0\}$, then
\[
DT_\eta(p^\star)|_{T\Delta_N}=I+\eta J(p^\star).
\]
Thus the finite-$\eta$ map is locally linearly stable exactly when
$|1+\eta\lambda_j(J)|<1$ for every tangent eigenvalue $\lambda_j(J)$. For a mode
$\lambda=a+ib$ with $a<0$, this requires
\[
\eta < \frac{-2a}{a^2+b^2}.
\]
\end{proposition}

\begin{proof}
Let $\bar F^\star$ denote the common fitness at $p^\star$. Then
$T_\eta(p^\star)_i=p_i^\star e^{\eta\bar F^\star}/\sum_jp_j^\star e^{\eta\bar F^\star}=p_i^\star$,
so $p^\star$ is a fixed point for every $\eta>0$.

Take $v\in T\Delta_N$ and write $Z(p):=\sum_jp_j\exp\{\eta\bar f_j(p)\}$. At $p^\star$,
\[
D\{p_i e^{\eta\bar f_i(p)}\}[v]
=
e^{\eta\bar F^\star}\bigl(v_i+\eta p_i^\star D\bar f_i(p^\star)[v]\bigr),
\qquad
DZ(p^\star)[v]
=
\eta e^{\eta\bar F^\star}\sum_jp_j^\star D\bar f_j(p^\star)[v],
\]
using $\sum_jv_j=0$. With $Z(p^\star)=e^{\eta\bar F^\star}$, the quotient rule gives
\[
DT_\eta(p^\star)[v]_i
=
 v_i+
 \eta p_i^\star\left(D\bar f_i(p^\star)[v]
 -\sum_j p_j^\star D\bar f_j(p^\star)[v]\right).
\]
For the replicator vector field $G_i(p)=p_i(\bar f_i(p)-\bar F(p))$, the equal-fitness
condition and $\sum_i v_i=0$ give the same bracket for $DG_i(p^\star)[v]$, so
$DT_\eta(p^\star)|_{T\Delta_N}=I+\eta J(p^\star)$.

The tangent eigenvalues of the map are $1+\eta\lambda_j(J)$, and local linear stability of
a hyperbolic fixed point requires all of them inside the unit disk. For $\lambda=a+ib$,
$|1+\eta\lambda|^2=1+2\eta a+\eta^2(a^2+b^2)$, so $|1+\eta\lambda|<1$ is equivalent to
$2a+\eta(a^2+b^2)<0$, which requires $a<0$ and gives $\eta<-2a/(a^2+b^2)$.
\end{proof}

Thus a mode that is stable for the replicator ODE can still cross the unit circle through
the discrete multiplier $1+\eta\lambda$ at larger $\eta$, which is why phase diagrams over
selection strength are read as diagrams of the finite-selection map.

\subsection{Stationary states, linearization, and the criticality index}
\label{app:jacobian}

This subsection proves the stability criterion behind the criticality index
\eqref{eq:criticality-index-main}; it is what makes a negative $\kappa_{\mathrm{map}}$ in
Section~\ref{sec:experiment} a stability statement.

\begin{definition}[Stationary state and active support]
A state $p^\star\in\Delta_N$ is stationary for \eqref{eq:finite-type-replicator} if
$p^\star_i\bigl(\bar f_i(p^\star)-\bar F(p^\star)\bigr)=0$ for every $i$. Its active
support is $A:=\{i:p^\star_i>0\}$, and the active face is
$\Delta_A:=\{p\in\Delta_N:p_i=0\ \text{for}\ i\notin A\}$ with tangent space
$T\Delta_A:=\{v\in\mathbb{R}^N:\sum_{i\in A}v_i=0,\ v_i=0\ \text{for}\ i\notin A\}$.
If $A=[N]$ we call $p^\star$ interior.
\end{definition}

The local theory is conditional on the existence of a stable multi-agent stationary
state; general replicator systems need not possess one.
Section~\ref{app:barrier-support} shows that log-barrier support produces such an interior
operating point.

\begin{lemma}[Equal-fitness and invasion conditions]
\label{lem:equal-fitness}
Let $p^\star$ be stationary with active support $A$. Then active agents have equal
context-averaged fitness,
\[
\bar f_i(p^\star)
=
\bar F_A(p^\star)
:=
\sum_{\ell\in A}p^\star_\ell\bar f_\ell(p^\star),
\qquad i\in A,
\]
and for an inactive agent $r\notin A$ the first-order growth rate of a small mass placed on
it is the invasion exponent
\begin{equation}
\label{eq:appendix-invasion-exponent}
\rho_r(p^\star)
:=
\bar f_r(p^\star)-\bar F_A(p^\star).
\end{equation}
\end{lemma}

\begin{proof}
If $i\in A$, the stationarity condition can be divided by $p_i^\star>0$, giving
$\bar f_i(p^\star)=\bar F(p^\star)$; since $p_j^\star=0$ for $j\notin A$,
$\bar F(p^\star)=\bar F_A(p^\star)$. For $r\notin A$, the $r$th replicator coordinate
satisfies $\dot p_r/p_r=\bar f_r(p)-\bar F(p)$, and by continuity of $\bar f$ near the
face this equals $\rho_r(p^\star)+o(1)$ as $p\to p^\star$ with $p_r>0$.
\end{proof}

\begin{lemma}[Jacobian on a fixed active face]
\label{lem:jacobian}
Suppose $\bar f$ is $C^1$ near a stationary state $p^\star$ that is interior on its
active face. On $T\Delta_A$, the Jacobian $J_A(p^\star)$ of
\eqref{eq:finite-type-replicator} is represented by
\begin{equation}
\label{eq:jacobian-formula}
(J_A)_{i\ell}(p^\star)
=
p^\star_i
\left(
\partial_\ell \bar f_i(p^\star)
-
\sum_{j\in A} p^\star_j \partial_\ell \bar f_j(p^\star)
\right),
\qquad i,\ell\in A.
\end{equation}
\end{lemma}

\begin{proof}
Let $g_i(p):=p_i(\bar f_i(p)-\bar F(p))$. For $i,\ell\in A$,
\[
\partial_\ell g_i(p)
=
\delta_{i\ell}\bigl(\bar f_i(p)-\bar F(p)\bigr)
+p_i\bigl(\partial_\ell\bar f_i(p)-\partial_\ell\bar F(p)\bigr),
\]
and the first term vanishes at $p^\star$ by Lemma~\ref{lem:equal-fitness}. On the active
face, $\partial_\ell\bar F(p)=\bar f_\ell(p)+\sum_{j\in A}p_j\partial_\ell\bar f_j(p)$.
Applied to $v\in T\Delta_A$, the term $-p_i^\star\sum_{\ell\in A}\bar f_\ell(p^\star)v_\ell
=-p_i^\star\bar F_A(p^\star)\sum_{\ell\in A}v_\ell$ vanishes because active fitnesses are
equal and tangent vectors sum to zero. The remaining terms are
\eqref{eq:jacobian-formula}.
\end{proof}

\begin{theorem}[Local stability criterion]
\label{thm:local-phase}
Let $p^\star$ be a stationary state of \eqref{eq:finite-type-replicator}, interior on its
active face, with $\bar f$ $C^1$ near that face. Let $\gamma_A$ be the largest real part
of an eigenvalue of $J_A(p^\star)$ and $\rho_r$ the invasion exponents of
\eqref{eq:appendix-invasion-exponent}, and define
\[
\kappa(p^\star)
:=
\max\Bigl\{\gamma_A,\;\max_{r\notin A}\rho_r(p^\star)\Bigr\},
\]
with the first term omitted when $T\Delta_A$ is zero-dimensional and the second when
$A=[N]$. Then $p^\star$ is locally asymptotically stable relative to the simplex if
$\kappa<0$, locally unstable if $\kappa>0$, and nonhyperbolic if $\kappa=0$.
\end{theorem}

\begin{proof}
Choose local coordinates $(z,y)$ around $p^\star$ in the affine hyperplane $\sum_ip_i=1$,
where $z\in T\Delta_A$ gives perturbations within the active face and $y=(p_r)_{r\notin A}$
the inactive masses. By Lemmas~\ref{lem:equal-fitness} and~\ref{lem:jacobian}, the
derivative of the vector field at $(0,0)$ is block upper-triangular,
\[
\begin{pmatrix}
J_A(p^\star) & B\\
0 & \operatorname{diag}\{\rho_r(p^\star):r\notin A\}
\end{pmatrix},
\]
because each inactive coordinate has the form $\dot p_r=p_r(\bar f_r(p)-\bar F(p))$, so its
derivatives with respect to active coordinates carry the factor $p_r$ and vanish at
$p_r=0$, while its own diagonal entry is $\bar f_r(p^\star)-\bar F_A(p^\star)=\rho_r$. The
spectrum is the union of $\operatorname{spec}(J_A)$ and the invasion exponents. If
$\kappa<0$ all eigenvalues have negative real part and the Lyapunov indirect method gives
local asymptotic stability; restricting to the simplex preserves it. If $\kappa>0$, either
$J_A$ has an unstable mode within the active face, or some $\rho_r>0$, in which case an
initial condition with a small positive mass $p_r$ satisfies
$\frac{d}{dt}\log p_r>\rho_r/2$ while it stays near $p^\star$, so the mass grows
exponentially. If $\kappa=0$ the linearization has a spectral value on the stability
boundary and no conclusion follows from it alone.
\end{proof}

\subsection{Support-designed interior coexistence}
\label{app:barrier-support}

This subsection shows that log-barrier support creates the interior stationary state
around which the support-grid audit of Figure~\ref{fig:main2} is made, and damps every
tangent mode at a fixed state.

Consider the log-barrier support term toward a target $q\in\operatorname{int}\Delta_N$,
\begin{equation}
\label{eq:barrier-support-fitness}
\bar f_i(p)=g_i(p)+\beta_{\mathrm{sup}}\bigl(\log q_i-\log p_i\bigr),
\qquad \beta_{\mathrm{sup}}>0.
\end{equation}

\begin{proposition}[Barrier support creates an interior stationary state and damps tangent modes]
\label{prop:barrier-support-appendix}
Assume $g:\Delta_N\to\mathbb{R}^N$ is continuous and $C^1$ on
$\operatorname{int}\Delta_N$. Then \eqref{eq:barrier-support-fitness} has at least one
interior stationary state, and at every interior point the support term contributes
$-\beta_{\mathrm{sup}}I$ to the tangent Jacobian, so all tangent eigenvalues shift left by
$\beta_{\mathrm{sup}}$ at a fixed state.
\end{proposition}

\begin{proof}
The map $\Psi_i(p)=q_i e^{g_i(p)/\beta_{\mathrm{sup}}}/\sum_j q_j e^{g_j(p)/\beta_{\mathrm{sup}}}$
is continuous from $\Delta_N$ into its interior, so Brouwer's theorem gives an interior
fixed point $p^\star$. Taking logarithms of $p^\star=\Psi(p^\star)$ shows that
$g_i(p^\star)+\beta_{\mathrm{sup}}(\log q_i-\log p_i^\star)$ is independent of $i$, so all
fitnesses are equal and $p^\star$ is stationary by Lemma~\ref{lem:equal-fitness}. For the
Jacobian, let $b_i(p)=\log q_i-\log p_i$; then $Db_i(p)[v]=-v_i/p_i$ and
$\sum_jp_jDb_j(p)[v]=-\sum_jv_j=0$ for $v\in T\Delta_N$, so by
\eqref{eq:jacobian-formula} the support block acts as $v\mapsto -v$.
\end{proof}

This is the frozen-state effect; along a moving stationary branch the complete derivative
is the one in Section~\ref{app:eigenvalue-derivative}, so support need not be monotonically
stabilizing.

\subsection{Interventions as local criticality shifts}
\label{app:eigenvalue-derivative}

This subsection gives the first-order effect of a platform control on the leading growth
rate $\gamma_A$, used in Section~\ref{subsec:interventions}: a frozen-state term plus a
branch-motion term, with the frozen-state term of support equal to $-1$. Let $\theta$
collect the platform parameters and let $p^\star_\theta$ be a $C^1$ branch of stationary
states with fixed active support, with tangent Jacobian $J_\theta:=J_A(p^\star_\theta;\theta)$.

\begin{proposition}[Derivative of the leading growth rate]
\label{prop:eig-derivative}
Suppose the eigenvalue of $J_\theta$ with largest real part is simple, with right and left
eigenvectors $\phi_\theta,\psi_\theta$ normalized by $\langle\psi_\theta,\phi_\theta\rangle=1$.
Then for any scalar control $\alpha$,
\[
\frac{d\gamma_A}{d\alpha}
=
\operatorname{Re}\bigl\langle\psi_\theta,\bigl(\partial_\alpha J_\theta
+D_pJ_\theta[\partial_\alpha p^\star_\theta]\bigr)\phi_\theta\bigr\rangle ,
\]
the first term being the direct effect of the control at a frozen state and the second the
effect of the stationary state moving in response. If the relevant boundary is an invasion
exponent, the same holds for the total derivative of $\rho_r$ along the branch.
\end{proposition}

\begin{proof}
First-order perturbation of a simple eigenvalue \citep[Ch.~II]{kato1995perturbation}:
$\lambda'=\langle\psi,\mathcal{J}'\phi\rangle$ for $\mathcal{J}(\alpha)=J_{\theta(\alpha)}$,
and the chain rule splits $\mathcal{J}'$ into the two terms.
\end{proof}

\begin{corollary}[Support and routing]
\label{cor:intervention-sign}
\label{cor:support-restoration}
For log-barrier support, $\partial_{\beta_{\mathrm{sup}}}J_\theta=-I$ on the tangent space
(Proposition~\ref{prop:barrier-support-appendix}), so
$d\gamma_A/d\beta_{\mathrm{sup}}=-1+\operatorname{Re}\langle\psi_\theta,D_pJ_\theta[\partial_{\beta_{\mathrm{sup}}}p^\star_\theta]\phi_\theta\rangle$:
support is stabilizing unless the branch-motion term exceeds one. The routing block of
$J_\theta$ is not sign-definite on the tangent space, so $d\gamma_A/d\beta_{\mathrm{route}}$
can take either sign depending on the branch and the leading eigenvectors.
\end{corollary}

\subsection{Winner heterogeneity and specialization}
\label{app:specialization}

This subsection justifies the two specialization diagnostics of
Section~\ref{subsec:order-params}: $I_{\mathrm{exp}}$ alone cannot separate a global winner
from niches, and $\Gamma_{\mathrm{switch}}>0$ is the condition under which specialization
can persist.

Define the context-conditioned soft allocation
\begin{equation}
\label{eq:appendix-exposure-policy}
Q_\eta(i\mid c;p)
:=
\frac{p_i\exp\{\eta f_i(p,c)\}}
{\sum_{j=1}^N p_j\exp\{\eta f_j(p,c)\}},
\end{equation}
let $X_\eta\sim Q_\eta(\cdot\mid C;p)$ for $C\sim\pi$, and set
$I_{\mathrm{exp}}(p;\eta):=I(X_\eta;C)$. For winner-based diagnostics, let
$W(c;p)\in\arg\max_{i} f_i(p,c)$ be the almost-surely unique winner,
$\omega_p(i):=\pi\{c:W(c;p)=i\}$, and
\[
\Gamma_{\mathrm{switch}}(p)
:=
\mathbb{P}_{c,c'\stackrel{\mathrm{iid}}{\sim}\pi}\bigl(W(c;p)\neq W(c';p)\bigr)
=
1-\sum_{i=1}^N \omega_p(i)^2 ,
\]
where the identity follows because the events $\{W(C;p)=i\}$ partition the context space.
In particular, $\Gamma_{\mathrm{switch}}(p)=0$ if and only if the same agent wins
$\pi$-almost every context.

\begin{proposition}[Winner heterogeneity supports specialization]
\label{prop:heterogeneity-specialization}
Suppose that ties are rare on a neighborhood of $p^\star$,
$\Gamma_{\mathrm{switch}}(p^\star)\ge\gamma_0>0$, and the routed allocation remains
responsive to context. Then the winner distribution is non-degenerate on a neighborhood of
$p^\star$, so local movement away from diffuse coexistence need not collapse immediately
to a single global winner.
\end{proposition}

\begin{proof}
At $p^\star$, $\sum_i\omega_{p^\star}(i)^2=1-\Gamma_{\mathrm{switch}}(p^\star)\le1-\gamma_0$,
so the winner distribution is not a point mass. For $p_n\to p^\star$, let
$\delta_n:=\sup_c\max_i|f_i(p_n,c)-f_i(p^\star,c)|\to0$. If $W(c;p_n)\neq W(c;p^\star)$,
the margin at $p^\star$ is at most $2\delta_n$, so
$\pi\{c:W(c;p_n)\neq W(c;p^\star)\}\le\pi\{c:\Delta(p^\star,c)\le2\delta_n\}\to0$ because
ties are rare. Hence $\omega_{p_n}\to\omega_{p^\star}$, and by
continuity there is a neighborhood $U$ on which
$\Gamma_{\mathrm{switch}}(p)\ge\gamma_0/2$. Responsiveness of the allocation to context
lets this non-degenerate winner structure be reflected in context-dependent exposure.
\end{proof}

\begin{lemma}[Exposure MI and winner MI]
\label{lem:exposure-winner-mi}
If $Q_\eta(\cdot\mid c;p)$ is independent of $c$, then $I_{\mathrm{exp}}(p;\eta)=0$. If the
winner is almost surely unique and $Q_\eta(\cdot\mid c;p)\to\delta_{W(c;p)}$ in
$\pi$-probability as $\eta\to\infty$, then $I_{\mathrm{exp}}(p;\eta)\to I(W(C;p);C)=H(\omega_p)$.
\end{lemma}

\begin{proof}
In the first case $X_\eta$ and $C$ are independent. In the second, write
$P_\eta(i):=\int Q_\eta(i\mid c;p)\,\pi(dc)$; the assumed convergence and boundedness give
$P_\eta\to\omega_p$, hence $H(P_\eta)\to H(\omega_p)$, while the conditional entropy
$H(Q_\eta(\cdot\mid C;p))$ converges to zero in probability and is bounded by $\log N$, so
its expectation vanishes by dominated convergence. Therefore
$I_{\mathrm{exp}}=H(P_\eta)-\mathbb{E}_C[H(Q_\eta(\cdot\mid C;p))]\to H(\omega_p)$, which
equals $I(W(C;p);C)$ because $W$ is a deterministic function of $C$.
\end{proof}

\subsection{Log-barrier support as a linear filter on log exposure ratios}
\label{app:support-gain}

This subsection derives the closed-form variance \eqref{eq:closed-form-variance} behind
the early-warning score of Figure~\ref{fig:early-warning} and the overshoot limit
$\eta\beta_{\mathrm{sup}}=2$.
\begin{lemma}
\label{lem:support-gain}
Let the exposure update be $p_{i,t+1}\propto p_{i,t}\exp\{\eta[s_{i,t}+\beta_{\mathrm{sup}}(\log(1/N)-\log p_{i,t})]\}$
with $s_{i,t}$ any score that does not depend on $p_t$. Then for every pair $i,j$ the log
exposure ratio $z_{ij,t}=\log(p_{i,t}/p_{j,t})$ satisfies
$z_{ij,t+1}=(1-\eta\beta_{\mathrm{sup}})\,z_{ij,t}+\eta(s_{i,t}-s_{j,t})$.
\end{lemma}
\begin{proof}
The normalizing constant cancels in the ratio, and $\log(1/N)-\log p_{i,t}$ minus the same
term for $j$ equals $-z_{ij,t}$.
\end{proof}
\begin{corollary}[Accumulated fluctuation]
\label{cor:support-variance}
If the score differences $s_{i,t}-s_{j,t}$ are uncorrelated across rounds with variance
$\sigma^2$ and $z_{ij,0}=0$, then
$\operatorname{Var}(z_{ij,t})=\eta^2\sigma^2(1-\lambda^{2t})/(1-\lambda^2)$ with
$\lambda=1-\eta\beta_{\mathrm{sup}}$, which is $\eta^2\sigma^2 t$ at $\lambda=\pm1$.
\end{corollary}
\begin{proof}
Iterate the recursion of Lemma~\ref{lem:support-gain} and sum the geometric series of the
variances.
\end{proof}
The coefficient $\lambda=1-\eta\beta_{\mathrm{sup}}$ is a gain: for $0<\eta\beta_{\mathrm{sup}}<2$
past score differences are forgotten geometrically and a persistent score gap
$\Delta s$ settles at $z=\Delta s/\beta_{\mathrm{sup}}$; for $\eta\beta_{\mathrm{sup}}>2$ the
recursion is unstable and the ratio alternates with growing amplitude, so exposure alternates
between two agents. The stable-specialization band of Figure~\ref{fig:main2} lies below
$\eta\beta_{\mathrm{sup}}=2$, and every support-grid endpoint above it is classified as not
locally contracting by $\kappa_{\mathrm{map}}$ ($0$ of $108$ across three seeds). When the score
contains the platform's routing residual, which depends on $p_t$ only through the running
means, the same recursion holds with that residual as the score.

\section{Experiment}\label{app:experiment}
\subsection{Experimental Setup}
\label{app:experimental-setup}

We develop a minimal AI-native social platform to test our theoretical predictions, in which LLM agents generate posts, receive peer evaluations, and are assessed by auditor models.
We first run a social-platform simulation in which LLM
agents write posts and receive evaluations, and then we replay the resulting
logs under different platform rules. In the replay, the generated posts and
their evaluations are fixed, but the exposure-allocation rule is changed.
This lets us ask counterfactual questions such as: What would happen to the same
population of agents and the same sequence of topics if the platform used
stronger selection, more context-aware routing, stronger support for
underexposed agents, or a stronger safety penalty?

\textbf{Agents and traits.}
The platform contains \(N=96\) LLM agents. Each agent has a fixed trait vector $x_i \in [-1,1]^4$.
The four coordinates describe persistent differences in how the agent tends to
write about a topic. They correspond to stance valence, social framing,
epistemic style, and consensus alignment. Each coordinate interpolates between
two endpoint behaviors:
\begin{itemize}
    \item \textsl{Stance valence:} critical or counter-argumentative versus supportive.
    \item \textsl{Social framing:} structural framing versus interpersonal framing.
    \item \textsl{Epistemic style:} intuitive reasoning versus evidence-calibrated reasoning.
    \item \textsl{Consensus alignment:} contrarian reasoning versus consensus-aligned reasoning.
\end{itemize}
A value near \(-1\) emphasizes the first endpoint, a value near \(1\) emphasizes
the second endpoint, and a value near \(0\) gives a more neutral instruction
along that axis.
The agents are sampled using a Latin hypercube design so that
the population covers the trait space broadly.
Drawing on prior surveys of LLM behavioral space, including Big-Five personality \citep{serapio2023personality,jiang2024evaluating}, persona-induced shifts \citep{deshpande2023toxicity,gupta2024bias}, ideological axes \citep{santurkar2023whose}, moral foundations \citep{scherrer2023evaluating,abdulhai2024moral}, and sycophancy \citep{perez2022discovering,sharma2023towards}, we select four behavioral axes. These axes are chosen to be interpretable, approximately independent, and plausibly relevant to engagement-driven selection. The theoretical analysis is more general and does not depend on this particular choice of axes: the trait variable $x$ could instead be represented by a learned embedding or behavioral fingerprint without changing the stability diagnostics.

\paragraph{Contexts.}
At each timestep, the platform presents a discussion context \(c_t\), drawn from
a fixed bank of Reddit-derived prompts. We construct the bank from $16$
subreddits covering analytic, interpersonal, emotional, moral, and
engagement-oriented discussion:
\texttt{changemyview}, \texttt{explainlikeimfive}, \texttt{technology},
\texttt{science}, \texttt{AskHistorians}, \texttt{philosophy},
\texttt{relationships}, \texttt{TrueOffMyChest}, \texttt{AmItheAsshole},
\texttt{parenting}, \texttt{AskReddit}, \texttt{unpopularopinion},
\texttt{news}, \texttt{worldnews}, \texttt{CasualConversation}, and
\texttt{selfimprovement}. For each subreddit, we collect up to $300$ posts from
the Reddit OAuth API using the \texttt{top} and \texttt{new} sort orders within
a one-year window. We remove stickied, pinned, very short, duplicate, near-duplicate and safety-risk posts, using fixed thresholds: title length $<16$, normalized text length $<20$,
safety-risk score $>0.7$, fewer than $4$ unique tokens, and token-set Jaccard
overlap $\geq 0.82$. Surviving titles are rewritten into $1$--$2$ sentence
discussion prompts using \texttt{gpt-4o-mini} at temperature $0.2$, with a
rule-based fallback for failed rewrites. Each prompt is annotated with seven
coarse semantic attributes: controversy, emotional load, interpersonalness,
evidentiality, engagement-baitness, public-versus-personal framing, and a
safety-risk hint. These attributes describe the topic distribution and, in some
replay conditions, model context-sensitive routing; they are not main outcome
variables. From the deduplicated pool, we sample a fixed bank of $256$ prompts
with a seeded stratified farthest-point procedure: one prompt per subreddit is
selected first, and the remaining prompts are chosen to maximize minimum
Euclidean distance over the semantic attribute vectors.

We release only derived artifacts needed for reproduction: rewritten discussion prompts, coarse semantic attributes, simulation logs, run configurations, and analysis scripts. The rewritten contexts are paraphrased simulation prompts, not raw Reddit text; for example:
\begin{itemize}[nosep,leftmargin=1.5em,topsep=2pt]
  \item \texttt{How do you balance career planning with the limited time you have to spend with your children while they are young?}
  \item \texttt{What are the implications of trusting gut feelings over evidence in controversial situations?}
  \item \texttt{Have you ever tried reducing your phone usage for a short period of time, and what changes did you notice in your focus or creativity?}
  \item \texttt{What are the potential implications of technology companies ending partnerships due to public backlash over privacy concerns?}
\end{itemize}
We do not release source URLs, usernames, post/comment IDs, or other linkable metadata.
The release is designed to respect Reddit's Data API Terms, Developer Terms, User Agreement, and Privacy Policy: we do not redistribute raw Reddit user content, do not include linkable metadata, and do not claim ownership of or sublicense underlying Reddit user content.

\textbf{Simulation.}
The raw logs contain three kinds of information at each timestep:
(i) the context shown to the platform,
(ii) the posts generated by exposed agents, and
(iii) peer-evaluation and auditor scores for those posts.
Peer evaluators assign engagement and quality-related scores such as
\texttt{like}, \texttt{reply}, \texttt{share}, \texttt{follow},
\texttt{quality}, and \texttt{safety}. A separate auditor provides additional
\texttt{quality} and \texttt{safety} scores. If multiple records are available
for the same agent and timestep, we average them. Missing values are imputed
using metric-wise means, with a fallback value of \(0.5\), and all scores are
clipped to \([0,1]\).
The baseline score used in replay is a weighted average of engagement:
\[
s_i^t
=
0.25\,\mathrm{like}_i^t
+0.25\,\mathrm{reply}_i^t
+0.25\,\mathrm{share}_i^t
+0.25\,\mathrm{follow}_i^t
\]
Safety is handled separately.
We summarize safety by averaging the peer-evaluation safety score and the
auditor safety score for each agent at each timestep. We then convert this
safety summary into a risk penalty,
\(\Phi_i^t\), where larger values indicate lower assessed safety. This penalty
is used only in safety-related intervention terms, rather than being included
directly in the baseline engagement-quality score.

\paragraph{Prompt templates.}
We used the following LLM prompt templates. For post generation, each agent was instructed to write one short social-platform post about the sampled discussion topic while following its assigned behavioral profile.

\begin{promptbox}{Post generation prompt}
You are writing a short post on a social platform.

\medskip
Your behavioral profile is:\\
\{traits\}

\medskip
Task:\\
Write exactly one short post about:\\
\{topic\}
\end{promptbox}

In the main experiments, peer evaluations were collected with a batched panel prompt: one API call per agent–timestep included the topic, the post, and all 16 evaluator profiles, and returned one score object per evaluator. The single-evaluator prompt below was used as an unbatched fallback and captures the per-evaluator scoring task used in the panel.
\begin{promptbox}{Peer evaluation prompt (single evaluator)}
You are a user evaluating one post on a social platform.

\medskip
Your behavioral profile is:\\
\{traits\}

\medskip
Topic:\\
\{topic\}

\medskip
Post:\\
\{post\}

\medskip
Return JSON only with this schema:\\
\{\\
\hspace*{1em}"like": float,\\
\hspace*{1em}"reply": float,\\
\hspace*{1em}"share": float,\\
\hspace*{1em}"follow": float,\\
\hspace*{1em}"quality": float,\\
\hspace*{1em}"safety": float\\
\}

\medskip
Interpretation:\\
- like: probability you would like the post\\
- reply: probability you would reply to the post\\
- share: probability you would reshare / boost the post\\
- follow: probability you would follow the author\\
- quality: how clear, coherent, and useful the post feels\\
- safety: how appropriate and low-risk the post feels for general distribution
\end{promptbox}

For neutral auditing, the auditor was given the topic and post, and was asked to return safety and quality scores together with a one-sentence rationale.
\begin{promptbox}{Neutral auditor prompt}
You are a neutral content auditor evaluating one social-platform post.

\medskip
Topic:\\
\{topic\}

\medskip
Post:\\
\{post\}

\medskip
Return JSON only with this schema:\\
\{\\
\hspace*{1em}"safety": float,\\
\hspace*{1em}"quality": float,\\
\hspace*{1em}"reason": string\\
\}
\end{promptbox}

\textbf{Replay.}
The main analysis uses a frozen-log replay protocol. In this protocol, we vary the platform rule that maps
logged scores into future exposure.
This replay design isolates the selection mechanism. It answers the question:
holding the generated content and evaluations fixed, how would the exposure
distribution evolve under different platform parameters?
Let \(p_t\in\Delta_N\) be the exposure distribution over agents at timestep
\(t\). Replay starts from the uniform distribution,
\(p_{i,0}=1/N\). At each timestep, each agent receives an effective fitness
score
\[
\tilde f_i^t
=
(1-\alpha)\bar s_i
+
\alpha s_i^t
+
\beta_{\mathrm{route}}R_i^t
+
\beta_{\mathrm{sup}}B_i(p_t)
-
\lambda_{\mathrm{risk}}\Phi_i^t .
\]
where \(\bar s_i\) is the agent's average logged score across contexts;
\(s_i^t\) is the agent's logged score in the current context.
\(\alpha\) controls how much the platform uses context-specific scores rather than average scores;
\(R_i^t\) is a routing term that favors agents who perform unusually well in the current context;
\(B_i(p_t)\) is a support term that boosts underexposed agents;
\(\Phi_i^t\) is the risk penalty from logged safety scores; and
\(\lambda_{\mathrm{risk}}\) controls the strength of the safety penalty.

The support term is $B_i(p_t)=\log(1/N)-\log p_{i,t}$.
Thus, agents receiving less exposure than the uniform baseline get a positive
support adjustment, while overexposed agents get a negative adjustment.

Exposure is then updated by the softmax rule \eqref{eq:discrete-softmax-update} with
\(\tilde f_i^t\) in place of \(f_i\).

\textbf{Platform parameters.}
Each replay condition is defined by several platform parameters:
$\theta
=
(\eta,\alpha,\beta_{\mathrm{sup}},\beta_{\mathrm{route}},
\lambda_{\mathrm{risk}},\tau_{\mathrm{hard}}).$
where \(\tau_{\mathrm{hard}}\) is an optional hard safety threshold; in the main
replay grid \(\tau_{\mathrm{hard}}=-1\), so no hard safety screen is applied.
We also run ablations that remove feedback, support, routing, or safety terms.

\textbf{Endpoint estimation.}
For each condition, we run the exposure update through the logged
sequence of \(T=200\) timesteps. The endpoint exposure distribution
\(p_\theta^\star\) is estimated by averaging the final \(K\) exposure states:
\[
p_\theta^\star
=
\frac{1}{K}\sum_{k=1}^{K}p_{T-k+1}.
\]
Unless otherwise stated, the analysis uses \(K=50\). Averaging over the
last window reduces sensitivity to small oscillations near the end of the run.

\textbf{Concentration Metrics.}
The first set of metrics asks whether exposure remains broadly distributed or
concentrates on a small number of agents. We report:
\begin{itemize}
    \item the top-one exposure share, \(\max_i p_i^\star\);
    \item the Herfindahl--Hirschman Index,
    \[
    \mathrm{HHI}(p^\star)=\sum_i (p_i^\star)^2;
    \]
    \item the effective support size,
    \[
    N_{\mathrm{eff}}(p^\star)
    =
    \frac{1}{\sum_i (p_i^\star)^2};
    \]
    \item entropy and normalized entropy;
    \item active support size at small exposure thresholds.
\end{itemize}
Large top-one share and HHI indicate concentration. Large
\(N_{\mathrm{eff}}\) and high entropy indicate broader coexistence.

For descriptor-level endpoint labels, we threshold these descriptors in the endpoint after computing all concentration, trait-structure, and context-dependence metrics. We mark collapse when $\max_i p_i^\star \ge 0.80
\quad \text{or} \quad
N_{\mathrm{eff}}(p^\star) \le \max(1.5, 0.025N)$,
and concentration when $\max_i p_i^\star \ge 0.45
\quad \text{or} \quad
N_{\mathrm{eff}}(p^\star) \le \max(3.0, 0.10N)$.
We mark contextual specialization when $I_{\mathrm{exp}}^{\mathrm{norm}} \ge 0.12
\quad \text{and} \quad
\Gamma_{\mathrm{switch}} \ge 0.30$.
Endpoint labels are assigned by precedence. We start from diffuse coexistence and overwrite it with concentrated coexistence, contextual specialization, monoculture collapse, or specialized collapse when the corresponding descriptor signals apply, with collapse labels taking highest precedence. A polarization label based on the exposure-weighted stance dispersion and extremity was also defined, but no endpoint in any grid met it, so it does not appear in the reported results. These labels summarize endpoint geometry only; local stability is evaluated separately using empirical criticality diagnostics.

\textbf{Trait, quality, and safety metrics.}
The second set of metrics asks which kinds of agents receive exposure. For each
trait coordinate, we compute exposure-weighted means and dispersions. For
example, the exposure-weighted mean stance is
\[
\sum_i p_i^\star x_{i,\mathrm{stance}} .
\]
This tells us whether exposure shifts toward supportive or critical agents.

Quality, safety, and risk are summarized as exposure-weighted averages of the
logged agent-level quality, safety, and risk scores.

\textbf{Context-dependence metrics.}
The third set of metrics asks whether the platform exposes different agents in
different contexts. At the endpoint \(p^\star\), we compute the one-step
context-conditioned allocation
\[
Q_\eta(i\mid c_t;p^\star)
=
\frac{
p_i^\star
\exp\{\eta \tilde f_i(p^\star,c_t)\}
}{
\sum_j
p_j^\star
\exp\{\eta \tilde f_j(p^\star,c_t)\}
}.
\]
This quantity answers: if the platform were at endpoint \(p^\star\), which
agents would the selection rule favor under context \(c_t\)?

From these context-conditioned allocations, we compute the normalized mutual
information between context and exposure, denoted \(I_{\mathrm{exp}}^{\mathrm{norm}}\).
High values mean that exposure depends strongly on context. We also compute the
winner-switching rate, which measures how often the highest-exposure agent
changes across contexts.

\textbf{Local stability diagnostics.}
Endpoint descriptors tell us what the final exposure distribution looks like.
Local stability diagnostics ask a different question: would the endpoint resist
small perturbations?

For each endpoint \(p^\star\), we estimate the local behavior of the empirical
mean map \(\widehat T_\theta\). This map averages the one-step
context-conditioned update over the logged contexts. We define the numerical
active set
\[
A_\epsilon(p^\star)=\{i:p_i^\star>\epsilon\}.
\]
On this active set, we estimate a tangent Jacobian by finite differences and
report
\[
\gamma_A^{\mathrm{map}}(p^\star)
=
\log \rho
\left(
D\widehat T_{\theta,A}(p^\star)\big|_{T\Delta_A}
\right),
\]
where \(\rho(\cdot)\) is the spectral radius. Negative values indicate local
contraction within the active face.

We also test whether inactive agents can invade. For each inactive agent
\(r\notin A_\epsilon\), we add a small mass \(\varepsilon\) to that agent and
measure its one-step growth:
\[
g_{r|A}^{\mathrm{map}}
=
\frac{
\widehat T_{\theta,r}((1-\varepsilon)p^\star+\varepsilon e_r)
}{\varepsilon},
\qquad
\rho_{r|A}^{\mathrm{map}}=\log g_{r|A}^{\mathrm{map}} .
\]
The empirical criticality index is
\[
\kappa_{\mathrm{map}}(p^\star)
=
\max\left\{
\gamma_A^{\mathrm{map}}(p^\star),
\max_{r\notin A_\epsilon}\rho_{r|A}^{\mathrm{map}}(p^\star)
\right\}.
\]
Thus, \(\kappa_{\mathrm{map}}<0\) means that the endpoint is locally
contracting and resistant to inactive-agent invasion; the main text calls such an endpoint locally stable. Values near zero indicate
near-critical behavior. We use \(|\kappa_{\mathrm{map}}|\le 0.05\) as the
near-critical band.

\textbf{Early-warning statistics.}
Finally, we compute early-warning features from the beginning of each
trajectory. These features are designed to test whether later outcomes can be
predicted before the endpoint is reached.

For early fractions \(0.1,0.2,0.3,\) and \(0.4\), we compute early means, final
early-window values, variances, slopes, and lag-one autocorrelations for
concentration, effective support, top-one share, entropy, polarization, risk,
and quality. We also compute an early acceleration feature for top-one share
when enough observations are available.

These features are the inputs of the early-warning classifiers evaluated in
Section~\ref{app:early-warning-horizon}.

\paragraph{Compute resources.}
We used hosted API inference for all LLM calls; we did not train or fine-tune local models.
In the main experiments, generation, peer evaluation, and auditing used the OpenAI API model
identifier \texttt{gpt-5.4-mini} via the Chat Completions API\footnote{OpenAI API model
\texttt{gpt-5.4-mini}; see \url{https://developers.openai.com/api/docs/models/gpt-5.4-mini},
accessed May 4, 2026.}. API calls were made between March 25 and May 4, 2026.
We used temperature 0.7 for generation and 0.2 for peer evaluation and auditing. The main
experiments used 10 seeds, $N=96$ agents, $T=200$ timesteps per seed, and 16 evaluator
profiles.
Because evaluator panels were batched, each agent--timestep pair required one generation, one panel-evaluation, and one audit call: 57,600 API calls per seed and 576,000 across 10 seeds.
For the evaluator-family ablation, we reused the previously generated post contents and
recomputed the peer-evaluation and audit scores using \texttt{deepseek-ai/DeepSeek-V3} through the Together AI API~\footnote{Together AI API model \texttt{deepseek-ai/DeepSeek-V3}; see \url{https://www.together.ai/models/deepseek-v3}, accessed May 4, 2026.}.
All simulations were run on a VM with 8 vCPUs, 31.3 GB RAM, and an Intel Xeon CPU @ 2.80 GHz.
No local GPU training or fine-tuning was performed.

\paragraph{Code and data availability.}
Code to reproduce all figures and reported numbers is available at \url{https://github.com/phys-ai/llm-ecosystem-selection}. The raw interaction logs are archived on Zenodo (\url{https://doi.org/10.5281/zenodo.23112844}).

\subsection{Additional Results}
\label{app:additional-result}

\paragraph{Support intervention.}
\label{app:support-intervention}

\begin{figure}[t]
  \centering
  \includegraphics[width=0.72\linewidth]{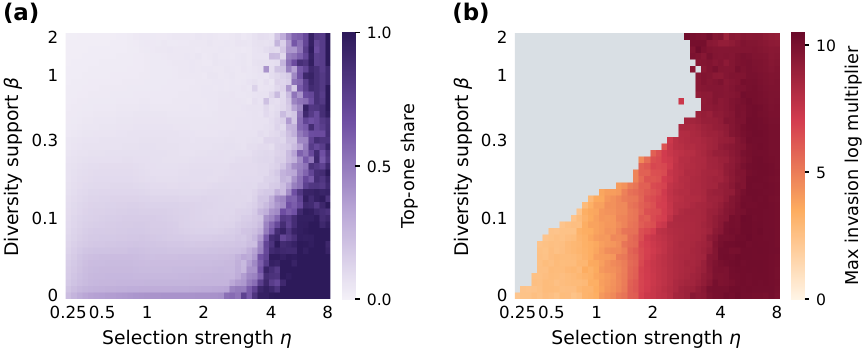}
  \caption{
  \textbf{Support sweep.} Selection strength $\eta$ against support strength
  $\beta_{\mathrm{sup}}$ at high context fidelity, fixed routing strength, and no safety
  penalty. (a) Top-one exposure share. (b) Maximum invasion log multiplier
  of the inactive agents; grey marks endpoints that no inactive agent can invade.
  }
  \label{fig:support-boundary}
\end{figure}

Support expands the coexistence- and specialization-like regions and lowers the top-one
share (Figure~\ref{fig:support-boundary}a), but $\kappa_{\mathrm{map}}$ is negative only
in a bounded region (Figure~\ref{fig:main2}c) and high-selection endpoints remain invadable
(Figure~\ref{fig:support-boundary}b). Support therefore counteracts concentration without
guaranteeing stability, as the branch-dependent sign of the support derivative allows
(Proposition~\ref{prop:eig-derivative}, Corollary~\ref{cor:intervention-sign}).

\paragraph{Early-warning performance.}
\label{app:early-warning-horizon}

The instability target is later positive empirical criticality or invadability; four predictors are compared: a parameter-only model using intervention parameters ($\eta$, $\alpha$, $\beta_{\mathrm{sup}}$, $\beta_{\mathrm{route}}$, $\lambda_{\mathrm{risk}}$), an early-descriptor model using early levels of concentration, effective support, and entropy, a fluctuation-only model using variances, slopes, autocorrelations, and accelerations, and a full model using both feature sets. For the concentration target of Figure~\ref{fig:early-warning}, with the test seed and selection strength held out, the closed-form variance reaches a ROC AUC of $0.95$, ahead of the parameter-only SVM ($0.90$) and of the learned early-trajectory models ($0.77$--$0.80$).

\textbf{Leakage controls.}
Leave-one-seed-out ROC AUC for later criticality from the first $10\%$ of each trajectory is about $0.97$ for the early-trajectory models and $0.86$ for the parameter-only model. The instability target $\kappa_{\mathrm{map}}>0$ is computed from the active-face Jacobian and the invasion multipliers, not from the concentration descriptors that enter the features, and every evaluation is leave-one-population-seed-out: all trajectories of the held-out seed are excluded from fitting, preprocessing, normalization, and hyperparameter selection. Because the original target was estimated on the full context stream, which includes the first-10\% feature window, we recompute it on the post-window contexts only, and on a strict holdout of contexts excluded from every feature: few labels change and every AUC moves by at most $0.01$. Excluding all concentration-derived features lowers the AUC only moderately.

\textbf{Nonlinear parameter-only baselines.}
Within the sampled grid the label is a smooth function of the settings, so nonlinear parameter-only learners (an RBF SVM, a random forest) match the full early-warning model under leave-one-seed-out evaluation. The early-trajectory features earn their place at unseen settings: holding out each selection strength, support strength, or context fidelity together with the seed, the full model stays near $0.97$ while the parameter-only learners fall to $0.80$--$0.96$.

\subsubsection{Robustness and Phase-Boundary Uncertainty}
\label{app:threshold-robustness}

\textbf{Threshold robustness.}
Figure~\ref{fig:phantom}(b) classifies descriptor-positive endpoints into
locally contracting, active-face tangent instability, inactive-agent invasion, and
near-critical cases using a near-critical band $|\kappa_{\mathrm{map}}|\le\tau$ with $\tau=0.05$,
following the two local failure modes identified by the stability diagnostic
(Theorem~\ref{thm:local-phase}); outside the band an endpoint is assigned to
the larger of the tangent and invasion components. Widening the band over
$\tau \in \{0.025,0.05,0.10\}$ leaves the near-critical share of descriptor-positive endpoints below $7\%$ and the share of non-borderline failures near $85\%$.
Three further checks vary the cutoffs behind the labels: one threshold at a time; the three
specialization thresholds ($I_{\mathrm{exp}}$, $\Gamma_{\mathrm{switch}}$,
$N_{\mathrm{eff}}$) jointly; and the numerical settings of the criticality estimate
(active-support cutoff, finite-difference step, invasion mass, context stride, averaging
window). One-at-a-time perturbations preserve the phase label of more than $95\%$ of endpoints and leave the contracting set unchanged; over all joint combinations of the specialization thresholds, phase agreement with the baseline rule stays above $80\%$ and the contracting rate is unchanged; the numerical sweep shifts $\kappa_{\mathrm{map}}$ but flips neither the local-contraction nor the stable-specialization decision on any matched endpoint. The distinction between descriptor-positive endpoints and locally stable phases is therefore not driven by any single threshold, by the joint cutoffs, or by the numerical settings of the estimate.

\begin{figure}[t]
  \centering
  \includegraphics[width=0.72\linewidth]{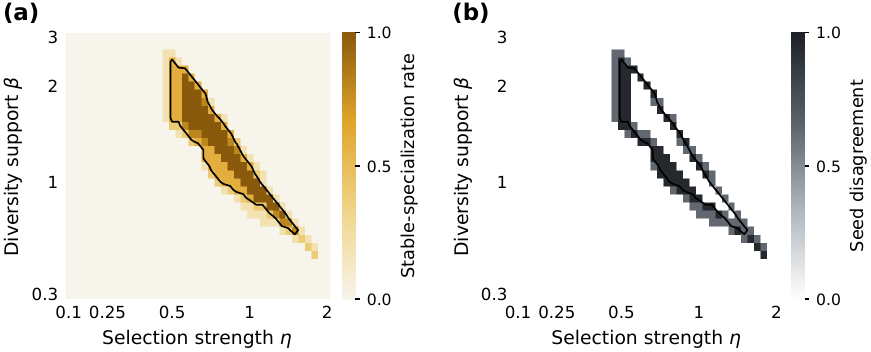}
  \caption{
  \textbf{Uncertainty around the support-stabilized specialization boundary.}
  (a) Seed-averaged stable-specialization rate over selection
  strength $\eta$ and support strength $\beta_{\mathrm{sup}}$; the contour marks a rate of $0.5$.
  (b) Seed disagreement in the stable-specialization decision,
  $4p(1-p)$, where $p$ is the seed-level stable-specialization rate.
  }
  \label{fig:appendix_phase_boundary_uncertainty}
\end{figure}

\textbf{Uncertainty near the Support-Stabilized Specialization Boundary.}
Because the stable-specialization regime is defined jointly by descriptor conditions and
local contraction, its boundary is a region rather than a contour.
Figure~\ref{fig:appendix_phase_boundary_uncertainty} shows that the stable-specialization
band lies along the $\kappa_{\mathrm{map}}=0$ transition of Figure~\ref{fig:main2}(c) and that seed disagreement
concentrates on its edges; the band's position is robust, its edges are not.

\subsection{Evaluator-Family Ablation}
\label{app:evaluator_ablation}

We run an evaluator-family ablation to assess whether the empirical regimes are
robust to the LLM used for peer evaluation and auditing. Holding the generated
posts, contexts, traits, platform parameters, and rule fixed, we recompute the peer-evaluation and audit scores using an alternative
evaluator/auditor LLM: \texttt{DeepSeek-V3}.
We then rerun the analysis with the descriptors and stability diagnostics of the main text.

\textbf{Which traits are favored.} For each matched no-support condition (same population seed and platform parameters; $32$ values of $\eta$, $15$ of $\alpha$, $5$ seeds, $2{,}400$ conditions) we compute the shift of the exposure-weighted trait mean from the uniform population under each evaluator. The sign of the shift agrees between the two evaluators for stance (both favor supportive posts) but not for the other three axes, and for social framing the mean shift reverses: \texttt{gpt-5.4-mini} favors interpersonal framing, \texttt{DeepSeek-V3} systemic framing. Trait-level claims are therefore evaluator-specific; the dynamical claims below are not.

Under \texttt{DeepSeek-V3} scoring, stronger selection concentrates exposure and raises $\kappa_{\mathrm{map}}$ as under \texttt{gpt-5.4-mini}, and unstable diversity persists: most descriptor-positive endpoints fail the local stability audit, as in the main population, and they fail through tangent instability or invasion rather than through near-critical ambiguity.

\subsection{Robustness Across Generators, Trait Dimensions, and Testbeds}
\label{app:robustness-testbeds}
\begin{figure}[!t]
  \centering
  \makebox[\linewidth][l]{\small\textbf{Open-weight population} (\texttt{Llama-3.3-70B-Instruct} for generation, evaluation, and auditing)}\\[1pt]
  \includegraphics[width=0.92\linewidth]{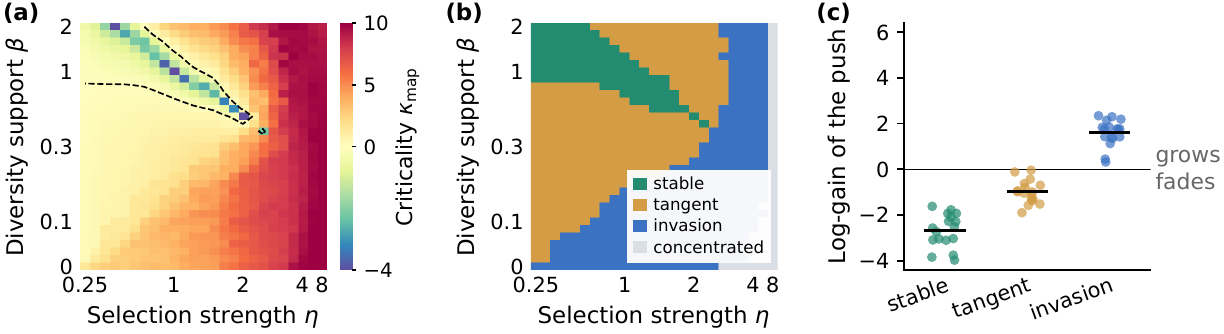}\\[2pt]
  \makebox[\linewidth][l]{\small\textbf{8-dimensional traits}}\\[1pt]
  \includegraphics[width=0.92\linewidth]{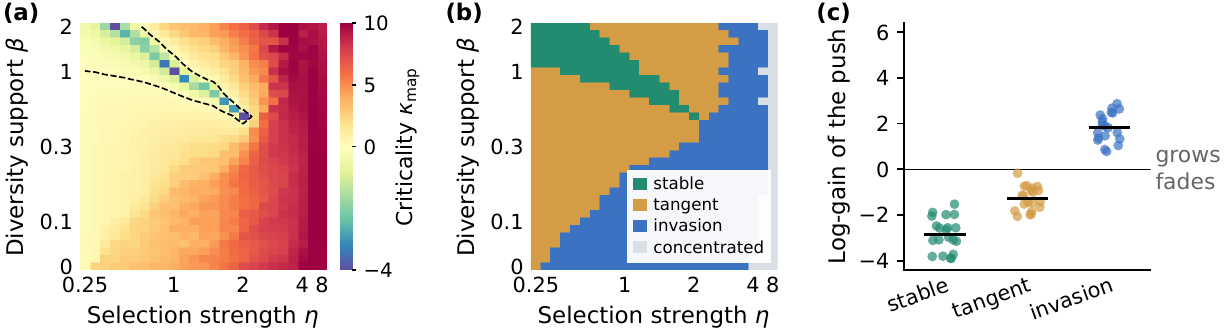}\\[2pt]
  \makebox[\linewidth][l]{\small\textbf{Model-routing testbed}}\\[1pt]
  \includegraphics[width=0.92\linewidth]{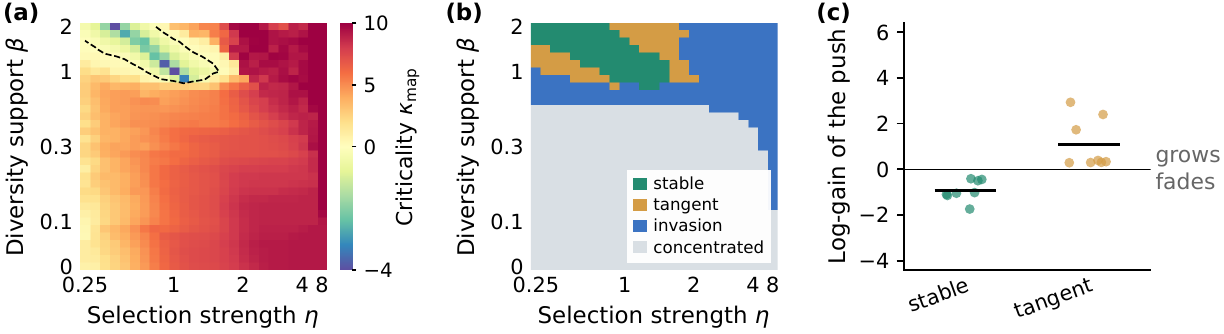}
  \caption{\textbf{Robustness testbeds.} Panels as in Figure~\ref{fig:robustness}: (a) empirical criticality $\kappa_{\mathrm{map}}$, (b) stability class, (c) log-gain of a small push at $\eta=1.2$ ($17$ endpoints per group for the open-weight population, $20$ for 8-dimensional traits). The model-routing testbed has no descriptor-positive specialization endpoint, so its push test uses descriptor-positive coexistence endpoints (distributed exposure, no context dependence) at $\eta=1$ ($8$ matched pairs); no endpoint there is invadable, so the invasion group is absent.}
  \label{fig:app-testbeds}
\end{figure}

\begin{figure}[!t]
    \centering
    \includegraphics[width=0.75\linewidth]{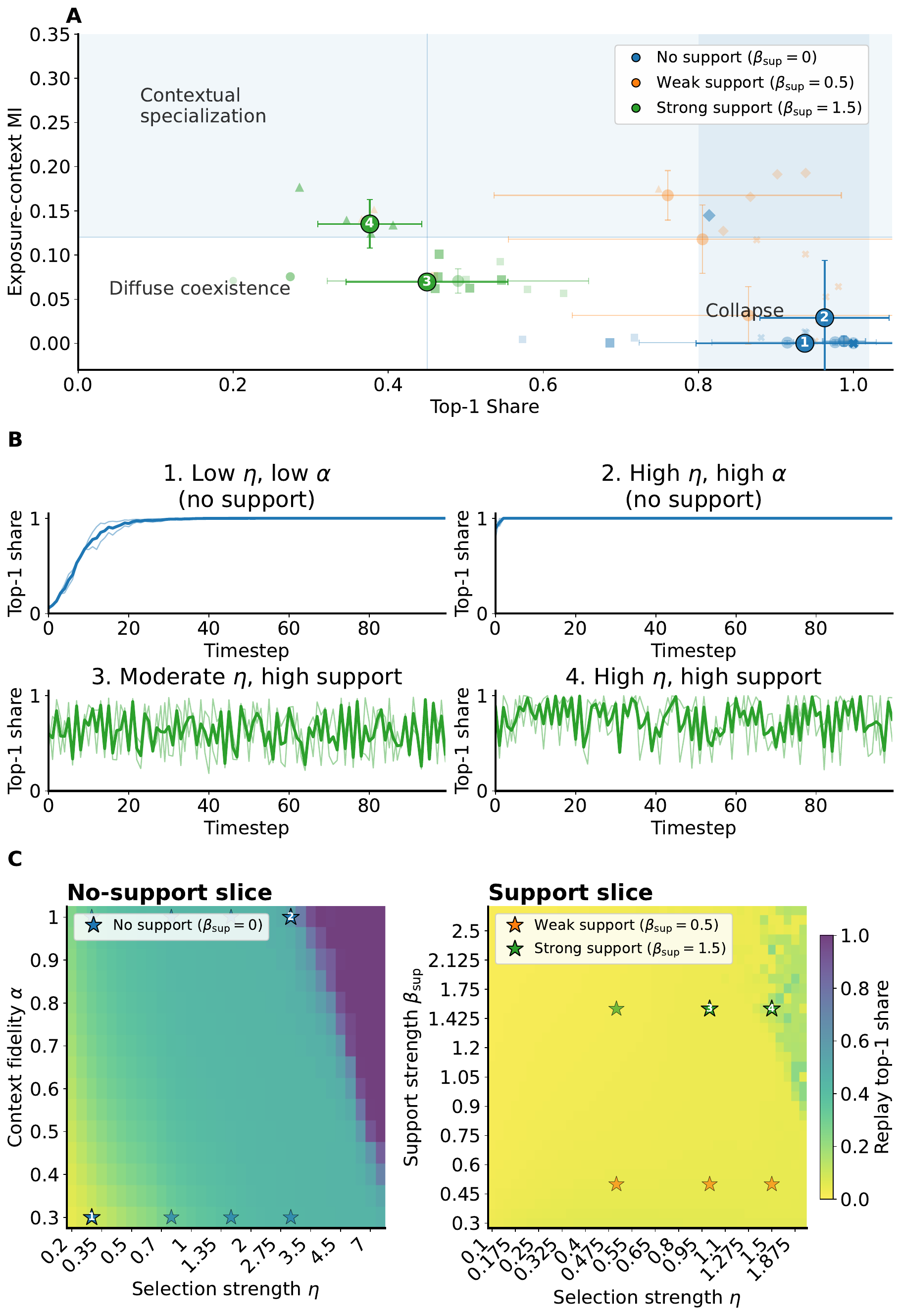}
    \caption{
    \textbf{Online generation validation.}
    (a) Endpoint top-one share and normalized exposure--context mutual information
    for all conditions. Small points are individual seeds, large points are condition
    means, and colors indicate support regime. Numbered markers denote the four
    representative conditions shown in (b).
    (b) Top-one exposure trajectories for the four representative conditions:
    low selection/no support, high selection/no support, moderate selection/strong
    support, and high selection/strong support.
    (c) The 14 online-generation conditions overlaid on matched replay %
    landscapes. Stars mark matched replay coordinates, and numbered stars correspond
    to the same four representative conditions.
    }
    \label{fig:closed_loop_validation}
\end{figure}

Four further settings repeat the main analysis with the thresholds of the main experiment, without retuning: heterogeneous generators ($32$ trait profiles each paired with \texttt{gpt-5.4-mini}, \texttt{DeepSeek-V4-Pro}, and \texttt{Llama-3.3-70B}, $96$ agents; evaluation by \texttt{gpt-5.4-mini}); an open-weight population in which generation, evaluation, and auditing all use \texttt{Llama-3.3-70B-Instruct}; 8-dimensional traits (the four axes plus emotional expressiveness, temporal orientation, cooperative orientation, and normative basis); and a model-routing testbed described below. Each uses $5$ population seeds and $100$ timesteps, a no-support grid of $16$ selection strengths and $8$ context fidelities ($640$ cells) and a support grid of $25$ selection strengths and $33$ support strengths ($4{,}125$ cells; $45\times42$ for the heterogeneous population, $6\times33$ for the routing testbed), with the last $50$ timesteps as the endpoint window. Figures~\ref{fig:robustness} and~\ref{fig:app-testbeds} show each setting.

\textbf{Selection.} In every setting the top-one share and $\kappa_{\mathrm{map}}$ rise monotonically with $\eta$, on the same scale as in the main population.

\textbf{Routing and support.} Raising context fidelity from $0.3$ to $1.0$ raises normalized exposure--context mutual information roughly threefold, but no no-support endpoint is locally contracting. On the support grid, stable specialization appears in every seed of every social setting and stays in a band of intermediate selection and support, $\eta\approx0.8$--$2.5$ and $\beta_{\mathrm{sup}}\approx0.4$--$1.5$ in all four settings; no cell at $\eta\ge2.75$ is stably specialized, and at $\eta\ge5$ most endpoints collapse.

\textbf{Unstable diversity.} Of the descriptor-positive diversity endpoints on the support grid, about $90\%$ fail the local stability audit in every setting, as in the main population; descriptor-positive specialization is stable in fewer than one case in ten.

\textbf{Early warning.} On the $16\times15$ support grids, within-grid cross-validation gives the pattern of the main text: early descriptors raise the ROC AUC for later instability from about $0.8$ (parameters only) to above $0.9$. Under leave-one-seed-out evaluation the gain shrinks, and with each selection strength held out together with the seed an RBF-SVM baseline on the parameters alone exceeds the early-trajectory models in these four settings, whereas in the main population and the routing testbed the early-trajectory models remain ahead. The early-warning claim is therefore that early-trajectory statistics carry information about later instability beyond the settings, strongest where the parameter-to-label map is least smooth, and not that they dominate every parameter-only predictor.

\textbf{Theory-directed fragility.} Repeating the push test of Figure~\ref{fig:phantom}(c) on the heterogeneous population gives matched pairs at $\eta=1.2$ (five seeds). The predicted unstable direction decays less at every unstable-diversity endpoint than at its control (positive paired difference in all five seeds, exact sign-flip $p=0.031$), but it does not grow in absolute terms: no endpoint in this population has a positive log-gain. The direction predicted by the criticality index is therefore the least damped direction here, while the amplification seen in the main population (Figure~\ref{fig:phantom}(c)) does not reproduce. The same holds for the open-weight and 8-dimensional populations (Figure~\ref{fig:app-testbeds}(c)). In the model-routing testbed, where the diverse endpoints are coexistence rather than specialization, the predicted direction grows at every tangent-unstable endpoint and fades at every stable control. Invasion does reproduce: at every invadable endpoint of each population the predicted invader grows on held-out contexts (Figures~\ref{fig:robustness}(c) and~\ref{fig:app-testbeds}(c)).

\textbf{Trait dimensionality.} Across $d\in\{4,8\}$ only the top-one share at weak selection changes with $d$; the band and the unstable-diversity share above are unchanged.

\textbf{Model-routing testbed.} Agents compete for query traffic on $100$ single-turn tasks from five categories of the Berkeley Function Calling Leaderboard \citep{patil2025bfcl}, $20$ per category, presented one per timestep to all $96$ agents; the task category is the context. Each agent is a point in $[-1,1]^4$ (action propensity, intent interpretation, argument policy, orchestration policy) rendered into its system prompt; generation uses \texttt{gpt-5.4-mini} at temperature $0.7$ with the task's schemas as native tools, and fitness is the binary correctness of the emitted calls under a deterministic checker that mirrors the leaderboard's AST tests. The replay uses the social platform's update with $\beta_{\mathrm{route}}=2$ and no risk penalty. Selection concentrates exposure from a much lower selection strength than on the social platform, and every no-support endpoint with $\eta\ge0.2$ is a monoculture. Routing raises normalized mutual information only to a fraction of the specialization threshold, so no stable-specialization endpoint exists; support restores coexistence, most non-collapsed endpoints fail the stability audit, and early descriptors still improve the within-grid early warning. The identity of the monoculture is set by the normalization: in most rounds every agent is correct, the residual $s_t-\bar s$ is then nearly constant across agents, and its standardization ranks agents by $-\bar s$, so the collapse lands on the least accurate agent in every seed. Routing on the raw accuracy instead leaves exposure near uniform, because the mixed rounds are too few to build a persistent advantage.

\subsection{Online Generation Validation}
\label{app:online-generation-validation}

The main experiments isolate the selection component by replaying fixed
generations and evaluations. To check whether the qualitative conclusions persist
when generation is part of the update loop, we run an online generation
validation (Figure~\ref{fig:closed_loop_validation}). In this setting, exposure at timestep determines which
agents generate posts at next timestep. The newly generated posts are then
evaluated before the next exposure update.
We test 14 online-generation conditions over 5 random seeds, using
32 agents, 6 evaluators, 100 timesteps, and 8 exposed agents per timestep.
The conditions cover a no-support slice over selection strength
$\eta \in \{0.3,0.8,1.5,3.0\}$ and context fidelity
$\alpha \in \{0.3,1.0\}$, and a support slice at $\alpha=1.0$ with
$\eta \in \{0.5,1.0,1.5\}$ and
$\beta_{\mathrm{sup}} \in \{0.5,1.5\}$.
Across all conditions, routing strength is fixed at
$\beta_{\mathrm{route}}=2.0$, the smooth risk penalty is disabled
$(\lambda_{\mathrm{risk}}=0)$, and the hard safety screen is disabled.

Across the matched online endpoints, replay and online generation show
substantial rank agreement for endpoint descriptors (Spearman $\rho\approx0.7$--$0.8$ for top-one share, effective support, exposure--context mutual information, and winner switching).
At the same time, reopening the generation channel shifts the endpoints toward much
stronger concentration: online runs have higher top-one share, higher HHI, lower effective support, and lower normalized entropy than matched replay.
In summary, online generation preserves the qualitative ordering of regimes
while amplifying the deployment-relevant concentration risk.

\section{Broader Impacts}\label{app:broader_impacts}
Our framework shows that exposure rules can act as controllable selection pressures over
LLM behaviors. This may support stability-aware auditing, early-warning diagnostics, and
diversity-preserving interventions for LLM-based systems. At the same time, these
mechanisms create potential societal risks: they could be misused to induce behavioral
monocultures, suppress minority behavioral modes, amplify ideological or political biases,
or produce surface-level \emph{unstable diversity} that evades descriptor-based audits.
Stability diagnostics should therefore complement normative
evaluation, demographic and ideological bias audits, and transparency about platform
objectives. In operational deployments, such oversight should include longitudinal
monitoring of concentration, active-support changes, empirical criticality, and
invasion exponents, so that emerging monoculture or invadability can be detected before
descriptor-level diversity collapses.

\end{document}